\documentclass[a4paper,11pt]{article}
\usepackage{graphicx,rotating,slashed,amsmath,xcolor,amssymb,amsfonts,colortbl,cite,subcaption}
\usepackage[totalheight = 23cm, totalwidth = 17cm]{geometry}
\usepackage{physics}
\usepackage{jheppub,amscd,braket,amsthm}
\usepackage{bm}
\numberwithin{equation}{section}

\definecolor{bluc}{cmyk}{1,1,0,0.1}
\definecolor{rossoCP3}{cmyk}{0,.88,.77,.40}
\definecolor{rosso}{cmyk}{0,1,1,0.4}
\definecolor{rossos}{cmyk}{0,1,1,0.55}
\definecolor{rossoc}{cmyk}{0,1,1,0.2}
\definecolor{verdes}{cmyk}{0.92,0,0.59,0.4}

\hypersetup{colorlinks, bookmarksopen, bookmarksnumbered,
citecolor=verdes, linkcolor=bluc, pdfstartview=FitH, urlcolor=rossos}

\usepackage{comment}

\usepackage{mdframed}

\newcommand{\mLb}{\mathcal{L}_{\beta}}
\newcommand{\mLbl}{\mathcal{L}_{\beta_{\ell}}}

\newcommand{\mD}{\mathcal{D}}

\newcommand{\bea}{\begin{eqnarray}}
\newcommand{\eea}{\end{eqnarray}}
\newcommand{\be}{\begin{equation}}
\newcommand{\ee}{\end{equation}}

\newcommand{\phia}{\phi_{\rm a}}
\newcommand{\Qa}{Q_{\rm a}}

\newcommand{\xia}{\xi_{\rm a}}

\newcommand{\VZ}[1]{{\color{teal}{[{\bf VZ}: #1]}}}

\definecolor{purpleheart}{rgb}{0.41, 0.21, 0.61}

\definecolor{limegreen}{rgb}{0.2, 0.8, 0.2}

\newcommand{\ud}{\,\mathrm{d}} 

\newcommand{\mN}{\mathcal{N}}
\newcommand{\mE}{ \mathcal{E}}
\newcommand{\End}{\mE^{(\rm nd)}}

\title{Dissipative effective field theories in Ohmic environments}

\author[a]{Perseas Christodoulidis}
\author[b]{and Vaios Ziogas}
\affiliation[a]{Department of Science Education, Ewha Womans University, Seoul 03760, Korea}
\affiliation[b]{School of Mathematics, University of Bristol, Woodland Road, Bristol BS8 1UG, U.K.}
\emailAdd{perseas@ewha.ac.kr, vaios.ziogas@bristol.ac.uk}

\abstract{We study Schwinger--Keldysh effective field theories in thermal Ohmic environments. Using the Brownian particle as a toy model we show how to restore the broken advanced shift symmetry with a dynamical compensator. We also consider Brownian-type local actions for photons and gravitons, which can only exist as gauge-fixed ones, and show that restoring manifest gauge symmetry requires the inclusion of dynamical degrees of freedom of the medium. 
We then investigate Schwinger--Keldysh constructions of abelian gauge theories in a thermal medium, in the normal and superconducting phases. We demonstrate that integrating out the photon yields the hydrodynamic theories of relaxed diffusion and pinned superfluid, respectively. For dynamical gravity, we show that dissipation of energy is always accompanied by dissipation of momentum, and construct the effective theory of a scalar field coupled to gravity in a dissipative medium.}

\begin{document}

\maketitle

\section{Introduction}
\label{sec:intro}

Effective field theories (EFTs) of open systems describe the dynamics of a system coupled to an environment whose degrees of freedom (dof) have been traced out (see e.g.~\cite{Sieberer:2015svu,Liu:2018kfw,Pajer:2026fuo}). In the Schwinger--Keldysh (SK) formalism they are formulated in terms of two types of fields, the retarded ones representing the observable dof of the system and the advanced ones related to the stochastic fluctuations of the environment~\cite{Schwinger:1960qe,Keldysh:1964ud,Feynman:1963fq}. The environment is often, though not necessarily, in thermal equilibrium, which is encoded in the dynamical Kubo--Martin--Schwinger (KMS) symmetry of the action~\cite{Kubo:1966fyg,Crossley:2015evo,Glorioso:2017fpd,Haehl:2018lcu}. These and related methods have been applied, among others, to spontaneously broken or approximate global symmetries~\cite{Hongo:2018ant,Hongo:2019qhi,Delacretaz:2021qqu,Armas:2018zbe}, gauge and higher-form symmetries~\cite{Landry:2021kko,Landry:2022nog,Creminelli:2024lhd,Salcedo:2024nex,Kaplanek:2025moq,Yoshimura:2026vil,Kaplanek:2026kpp,Abe:2026zlv}, and gravity and cosmology~\cite{LopezNacir:2011kk,Salcedo:2024smn,Lau:2024mqm,Salcedo:2025ezu,Christodoulidis:2025ymc,Christodoulidis:2025vxz,Salcedo:2026cqb,Lausdei:2026iwe,Yuwen:2026nsb,Ha:2026kie}.

In this work we consider the so-called Ohmic environments where the dissipative part of the retarded kernel is linear in frequency. The prototypical example of such an open system is the Brownian particle \cite{Feynman:1963fq,Chandrasekhar:1943ws,Caldeira:1981rx,Caldeira:1982iu}. In the context of hydrodynamics, an explicitly broken global symmetry is usually restored by a background field~\cite{Akyuz:2025bco,Armas:2021vku,Armas:2023tyx}. Here, we make this field dynamical in order to derive a local action with both retarded and advanced symmetries present and show how the standard Brownian action is recovered. Applying the same construction to photons and gravitons, we find that SK EFTs built only from the gauge field or the metric in an Ohmic environment cannot be local, manifestly gauge invariant and KMS invariant at once (see also \cite{Lau:2024mqm,Abe:2026zlv} for related arguments). This also implies that the previously found deformed advanced symmetries \cite{Salcedo:2024nex,Salcedo:2025ezu,Christodoulidis:2025ymc,Christodoulidis:2025vxz,Salcedo:2026cqb,Lausdei:2026iwe} are incompatible with the Onsager relations and the KMS symmetry. In particular, we show that a local Brownian action, i.e.~an action only in terms of the gauge field or metric, can be constructed in a specific gauge. Motivated by these arguments, we then investigate the SK constructions of electromagnetism in a medium, both in the normal and in the superconducting phase. We also demonstrate how relaxed $U(1)$ diffusion~\cite{Baggioli:2023tlc} and the pinned and relaxed superfluid~\cite{Delacretaz:2021qqu} emerge when we integrate out the photon. With dynamical gravity, we find that a local dissipative theory requires at least four dof of the medium, i.e.~dissipation of energy is always accompanied by dissipation of momentum, and construct the EFT of a scalar--gravity system in a dissipative medium, generalizing the construction of ref.~\cite{Lau:2024mqm}. 

The paper is organized as follows. In sec.~\ref{sec:ohmic} we construct Brownian analogues of electromagnetism and gravity in Ohmic environments. In sec.~\ref{sec:electromagnetism} we examine the normal and superconducting phases of a $U(1)$ gauge theory in a thermal medium. In sec.~\ref{sec:gravity} we construct a dissipative multi-clock EFT of gravity in a thermal medium up to quadratic order in the advanced fields. Finally, in sec.~\ref{sec:summary} we summarize our main findings.

\section{Ohmic environments} \label{sec:ohmic}
The general structure of a Schwinger--Keldysh action quadratic in the advanced (noise) variables is
\be 
S=\int\ud^dx\sqrt{-g} \,\Qa\cdot\left[\End+\tfrac12\,\mN\cdot\left(- \mD+i\,\Qa\right)\right] \,,
\label{eq:master1}
\ee
where $Q$ denotes the collective 
physical fields and $\Qa$ their advanced partners, $\mN$ the noise kernel which is a symmetric operator, $\End$ the non-dissipative part of the equations of motion (eom) and $\tfrac12\mN\cdot\mD$ the drift or friction term.\footnote{When $\mN$ is invertible any drift term $\Qa \cdot \tilde\mD$ can be written as $\tfrac12\,\Qa\cdot\mN\cdot\mD$ for a suitable $\mD$.} 
Thermal equilibrium at inverse temperature $\beta$, with a constant thermal vector $\beta^\mu=\beta u^\mu$, is encoded in the dynamical KMS symmetry \cite{Glorioso:2017fpd}, which in the semi-classical limit acts as (see also \cite{Haehl:2018lcu}) 
\be
Q\to\Theta Q\,,\qquad \Qa\to\Theta\big(\Qa+i\,\mLb Q\big)\,,
\label{eq:kms}
\ee
where $\Theta$ is the discrete transformation (time reversal, possibly combined with parity) under which $\End$ and $\mN$ are even and $\mLb Q$ is odd. Choosing the drift as $\mD=\mLb Q$ \cite{Jain:2020zhu} the KMS transformation flips the sign of the drift term $\mD\to-\mD$ and leaves  $\mathcal{N}$ invariant, and both combined leave the dissipative part invariant, while the non-dissipative part picks up an extra term
\be
S \to S + i\int \ud^d x\sqrt{-g} \,\mLb Q\cdot\End \, .
\label{eq:kmscheck}
\ee
This is a boundary term whenever $\beta^\mu$ generates a symmetry of the non-dissipative dynamics, as required by equilibrium. Therefore, in this work
\be
S=\int\ud^dx\sqrt{-g} \,\Qa\cdot\left[\End+\tfrac12\,\mN\cdot\left(- \mLb Q+i\,\Qa\right)\right] \,,
\label{eq:master}
\ee
will be our master action for thermal equilibrium, and we take the global thermal vector to point in the time direction, $\beta^\mu = \beta \delta^\mu_0$ with constant $\beta$. 

An \textit{Ohmic environment} is one in which the dissipative part of the retarded kernel is linear in frequency, $\mathrm{Im}\,K_{\rm R}(\omega,k)\simeq\gamma\,\omega$, within the frequency window of the EFT, which gives a friction term in the equation of motion \cite{Hongo:2018ant}. EFTs of dynamical electromagnetic fields in a medium, which contain such terms, were derived in ref.~\cite{Landry:2022nog},  starting from the hydrodynamic action of a global $U(1)$ charge coupled to a background gauge field and making that field dynamical, i.e.\ integrating over it in the path integral. 
In this section, we follow a different route: in both electromagnetism and gravity, we start from the free theory and add a local noise term without derivatives which fixes the drift term through the dynamical KMS symmetry. We observe that such actions make sense only as gauge-fixed ones, in the temporal gauge for electromagnetism  (as already pointed out
in ref.~\cite{Landry:2021kko}) and in the synchronous gauge for gravity. We call them \textit{Brownian} because they are local, have Ohmic friction, and are written only in terms of the gauge field or the metric, in analogy with the Brownian particle which we introduce in eq.~\eqref{eq:brownian}. To undo the gauge fixing while keeping the action local, we ``integrate in'' dynamical Stueckelberg fields that represent the dof of the medium, arriving at (subsets of) the actions of
refs.~\cite{Landry:2022nog,Lau:2024mqm}. Finally, we integrate out these fields to find the conditions under which a Brownian description is possible.

\subsection{Brownian motion}  \label{subsec:brownian}

As our starting point we consider Brownian motion, which shares some essential features with the open dynamics of a non-conserved global $U(1)$ charge, both in the normal and in the spontaneously broken phase, and thus can serve as a useful toy model for the electromagnetic systems we consider later on. Indeed, the dynamics of a Brownian free particle is described by the local action
\be \label{eq:brownian}
S =  \int \ud t \left[- \phia \left( \partial_t^2\phi + \gamma \partial_t\phi  \right) + {i \over \beta} \gamma \phia^2  + \dots  \right] \, ,
\ee
which is similar to systems with an approximate global $U(1)$ symmetry, where $\phi$ is interpreted as the Goldstone field or $\partial_t \phi$ as the charge, depending on whether we are in the normal or ordered phase. In \eqref{eq:brownian} the dots denote higher-derivative terms, which do not affect current conservation. 

The action has the physical shift symmetry $\phi \to \phi + c$, whereas the advanced symmetry $\phia\to\phia+c_{\rm a}$ is broken and this breaking is related to the non-conservation of the current \cite{Sieberer:2015svu,Delacretaz:2021qqu}. It is well known that this non-conservation arises when tracing out a many-body system of oscillators in thermal equilibrium that are coupled to the Brownian particle \cite{Caldeira:1981rx,Caldeira:1982iu}. In systems where $\phi$ is the Goldstone mode of a spontaneously broken $U(1)$ symmetry, the broken advanced symmetry obstructs the coupling of background gauge fields to the system, and it is usually restored by an additional non-dynamical field, either a spurion that transforms only under advanced shifts \cite{Akyuz:2025bco} or a background phase that shifts with $\phi$ \cite{Armas:2021vku,Armas:2023tyx}. Here we go one step further and make this field dynamical, which allows us to couple the system to a background gauge field and to derive the effective theory with techniques closer to ref.~\cite{Glorioso:2017fpd}.

If the current of the total system is conserved, the advanced symmetry is restored by a compensator $\psi$ whose advanced partner shifts like $\phia$, so that
\be \label{eq:Phia}
\Phi_{\rm a} \equiv \phia - \psi_{\rm a} \, ,
\ee
is invariant. Replacing $\phia\to\Phi_{\rm a}$ in the open part of \eqref{eq:brownian} is not enough: the KMS transformation \eqref{eq:kms}
\begin{align}
\Phi (t) &\rightarrow \Phi(-t) \,,\\
\Phi_{\rm a}(t) &\rightarrow \Phi_{\rm a}(-t) + i\beta (\partial_t \Phi)(-t) \,, 
\end{align}
with $\Phi \equiv \phi - \psi$, requires the drift term to be built from $\Phi$ as well, leading to an extended action
\be \label{eq:sopen}
S_{\rm extended} = \int \ud t \left(-\phia \partial_t^2\phi - \gamma  \Phi_{\rm a}  \partial_t\Phi + i{ \gamma  \over \beta} \Phi_{\rm a}^2  \right) \, .
\ee
Gauging the global shifts by coupling the fields to external sources and introducing the invariant combinations
\be \label{eq:BC}
B_{\mu } \equiv \partial_\mu \phi + A_{\mu} \, , \qquad C_{\mu } \equiv \partial_\mu \psi + A_{\mu} \, ,
\ee
and then adding a kinetic term for $\psi$, the full action becomes
\be \label{eq:Sfull}
S_{\rm full} =  \int \ud t \left[ B_{\rm a 0} B_{0} + \chi_\psi C_{\rm a 0} C_{0} - \gamma \, \Phi_{\rm a} \partial_t\Phi + i{\gamma \over \beta} \Phi_{\rm a}^2 \right]\, .
\ee
Note that the kinetic term of the compensator is essential: without it, varying with respect to $\psi$ sets $\Phi_{\rm a}=0$ and removes the open sector. This is analogous to the argument given in \cite{Lau:2024mqm} about the necessity of an ``environmental'' tensor in gravity without which the dynamics forces dissipation to vanish. Summing the two equations of motion gives the conservation of the total current $B_0+\chi_\psi C_0$, so charge is conserved in the full theory. 

To take the decoupling limit of eq.~\eqref{eq:Sfull} we rescale the invariant combinations of the $\psi$ field with the susceptibility, $e\equiv 1/\sqrt{\chi_\psi}$, $\tilde{C}_0 \equiv C_0/e$ and $\tilde{C}_{{\rm a}0} \equiv C_{{\rm a}0}/e$, and use $\partial_t\Phi = B_0 - C_0$ to obtain
\be
S = \int \ud t \left[ B_{{\rm a}0} B_{0} - \gamma \, \Phi_{\rm a} B_0 + i{\gamma \over \beta} \Phi_{\rm a}^2 \right] + \int \ud t \left[ \tilde{C}_{{\rm a}0} \tilde{C}_{0} + e\, \gamma \, \Phi_{\rm a} \tilde{C}_0 \right] \, .
\ee
In the limit $e\to 0$ the retarded compensator decouples, while the advanced one enters the first part of the action as a background field, recovering the action of \cite{Akyuz:2025bco} for $A_\mu=0$. 

We can verify that the action \eqref{eq:Sfull} is the correct enlarged description by showing that integrating out the compensator field recovers the Brownian action in a certain limit. Since $\psi$ appears linearly in \eqref{eq:Sfull}  
its integral produces a delta function
\be \label{eq:constraint}
\chi_{\psi} C_{\rm a 0} + \gamma \Phi_{\rm a} = c_{\rm a} \quad\Rightarrow\quad B_{\rm a 0 } = \partial_t\Phi_{\rm a} - {\Phi_{\rm a} \over \tau }   \, ,
\ee
where we set the integration constant $c_{\rm a}$ to zero due to the final-time condition on the advanced fields,\footnote{The same condition excludes the homogeneous solution $e^{t/\tau}$ of \eqref{eq:constraint}.} and defined
\be
\tau \equiv {\chi_\psi \over \gamma} \, .
\ee
The solution is 
\be \label{eq:Phia-sol1}
\Phi_{\rm a}(t) = - \int^{t_{\rm f}}_t \ud t'\, e^{-(t'-t)/\tau} B_{\rm a 0}(t')\, , 
\ee
or in Fourier space, with $f(t)=\int\frac{\ud\omega}{2\pi}e^{-i\omega t}f(\omega)$, 
\be \label{eq:Phia-sol2}
\Phi_{\rm a} (\omega) = - {\tau \over 1+ i\omega \tau } B_{\rm a 0}(\omega)\,.
\ee
Substituting back we obtain the reduced action
\be \label{eq:reduced}
\int {\ud \omega \over 2\pi} \left[ B_{\rm a 0 }(-\omega) B_{ 0 }(\omega)  + {\gamma \tau \over 1- i \omega \tau } B_{\rm a 0 }(-\omega) B_{ 0 }(\omega)  +   {i \gamma \tau^2  \over (1+ \omega^2 \tau^2 ) \beta} B_{\rm a 0 }(-\omega) B_{\rm a 0 }(\omega) \right] \, ,
\ee
where the compensator field is encoded in the action's non-locality. For $\tau\to\infty$, or $\chi_\psi\to\infty$ at fixed $\gamma$, the kernels become $\gamma/(-i\omega)$ and $i\gamma/(\beta\omega^2)$, which at $A_\mu=0$ yields the Brownian action \eqref{eq:brownian}. 
At finite $\tau$ the dissipative part of \eqref{eq:reduced} is Ohmic for $\omega\tau\gg1$ and cubic in $\omega$ for $\omega\tau\ll1$, implying that the limits $\omega\to0$ and $\tau\to\infty$ do not commute, because the finite-$\tau$ theory retains the conserved total charge. Finally, we note that the compensator field has a simple top-down interpretation: it is the center-of-mass variable for a Caldeira--Leggett model with a conserved $U(1)$ current (see App.~\ref{app:CL} for the explicit derivation).

\subsection{Ohm's law} \label{subsec:ohmlaw}
After gaining some intuition from the Brownian particle, we move to the abelian gauge field. The construction in this subsection up to eq.~\eqref{eq:temporal2} can also be found in \cite{Landry:2021kko}, which employed similar arguments to arrive at a dissipative action in electrodynamics, and the only difference here is the starting point, namely the requirement of a local noise term without derivatives that is consistent with the KMS symmetry. The analogue of Brownian motion in Maxwell's theory is a linear response current proportional to the electric field, i.e.~Ohm's law $J_i = \sigma E_i$, which suggests the local drift term $\sigma A_{{\rm a}i} E_{i}$. However, the electric field contains a piece without time derivatives \be
E_{i} \equiv F_{i0} \equiv \partial_i A_0 - \partial_t A_{i} \, ,
\ee
and becomes incompatible with KMS invariance because it requires a non-symmetric noise kernel, and therefore it is excluded as a possibility. As we argued at the beginning of sec.~\ref{sec:ohmic}, in writing a local KMS-invariant action, it is more convenient to first construct the noise term from which the drift follows. Because the Ohmic term contains a time derivative (the electric field), a local noise consistent with the KMS symmetry should contain no derivatives. The closest option is a spatial noise with the following action\footnote{A noise term with a non-zero temporal component induces a term $A_{\rm a 0} \partial_t A_0$ in the drift, thus violating the Gauss constraint, and further introducing spurious unstable solutions which are typically discarded. A time derivative of $A_0$ can exist in the equation of motion but it is understood as a first order correction and here we omit it for simplicity.}
\be \label{eq:temporal}
S = \int \ud^4 x \left( \epsilon F_{{\rm a} 0i}F_{0i} - {\kappa_{\rm B} \over 2} F_{{\rm a} ij} F_{ij}  - \sigma A_{{\rm a}i} \partial_t A_i + i {\sigma \over \beta} A_{{\rm a} i} A_{{\rm a}i} \right) \, ,
\ee
where both gauge symmetries are explicitly broken, thus it should be understood as (partially) gauge fixed. We observe that this action has the following retarded symmetry
\be  \label{eq:residual}
A_i \rightarrow A_i + \partial_i \lambda(\boldsymbol{x}) \, ,
\ee
where $\lambda$ is a time-independent function and which is a subset of the original gauge symmetry, whereas the same symmetry is absent in the advanced sector. This time-independent shift arises as a residual symmetry when imposing the temporal gauge $A_0=0$, with the electric field taking the form
\be
  E_i \xrightarrow{\text{G.F.}} -\partial_t A_i^{\rm temp} \, .
\ee
Thus, \eqref{eq:temporal} can be understood as being partially fixed in the temporal gauge, and in this sense the local Ohmic term $\sigma A_{\rm a i} E_i$ can be consistently added. Moreover, one has to impose the same gauge-fixing condition in the advanced sector, which amounts to performing the same gauge fixing on both legs of the contour. This is in fact essential to avoid overconstraining the system, which is achieved by discarding one of the four equations of motion. Since there are three remaining components of the physical gauge field, varying with respect to $A_{\rm a0}$ would give the Gauss constraint
\be
\partial_i \partial_t A_i = 0 \quad \Rightarrow \quad \partial_i E_i^{\rm L} = 0 \, ,
\ee
implying the longitudinal part of the electric field has to vanish (with appropriate boundary conditions), and this add another restriction on the allowed physical configurations. 
In summary, in the temporal retarded and advanced gauges the action becomes
\be \label{eq:temporal2}
S_{\rm SK} = \int \ud^4 x \left( \epsilon \, \partial_t A_{{\rm a} i} \partial_t A_{i} - {\kappa_{\rm B} \over 2} F_{{\rm a} ij} F_{ij}  - \sigma A_{{\rm a}i} \partial_t A_i + i {\sigma \over \beta} A_{{\rm a} i} A_{{\rm a}i} \right) \, ,
\ee
which has only the residual shift symmetry \eqref{eq:residual}. 

Now, we repeat the same steps we did for the Brownian particle. First, we restore the advanced symmetry
\be \label{eq:advanced_gauge_symmetry}
A_{{\rm a}i} \rightarrow A_{{\rm a}i} + \partial_i \lambda_{\rm a}(\boldsymbol{x}) \, .
\ee
where the function $\lambda_{\rm a}$ is time independent. At the path-integral level this symmetry is broken due to the boundary condition $A_{{\rm a}i}(t_{\rm f}) = 0$ that forces $\lambda_{\rm a}$ to be constant everywhere, thus it is understood as bulk symmetry, closer in notion to global symmetries. Restoring \eqref{eq:advanced_gauge_symmetry} requires a compensator field $\phia$ that shifts as $\phia \rightarrow \phia - \lambda_{\rm a}$ such that 
\be
B_{{\rm a}i} \equiv A_{{\rm a}i} + \partial_i \phia \, ,
\ee
is invariant under time-independent shifts by a function $\lambda_{\rm a}$. Including the compensator, with $B_i \equiv A_i + \partial_i \phi$ in the retarded sector, requires adding its kinetic term and an additional drift term to preserve the KMS symmetry (again in analogy with the Brownian particle)
\be \label{eq:temporal2.5}
S = \int \ud^4 x \left(\epsilon \partial_t A_{{\rm a} i}\partial_t A_{i}- {\kappa_{\rm B} \over 2} F_{{\rm a} ij} F_{ij}  + \chi \partial_t \phi_{\rm a} \partial_t \phi - \sigma B_{{\rm a} i} \partial_t B_i + i {\sigma \over \beta} B_{{\rm a} i} B_{{\rm a} i} \right) \, .
\ee
To understand the conditions under which \eqref{eq:temporal2} is valid, we integrate out the compensator; we first vary with respect to $\phi$ (to solve the equation of motion of $\phi_{\rm a}$) 
\be \label{eq:advanced_compensator}
\chi \partial_t \phi_{\rm a} + \sigma \partial_i B_{{\rm a} i} = 0 \quad \Rightarrow \quad \phi_{\rm a} =  {1 \over i \omega  + {\sigma k^2 \over \chi} } {\sigma  \over \chi}   i k_i  A_{{\rm a }i} \, ,
\ee
where we used the vanishing of advanced fields at the final time. Substituting back in the action we obtain a nonlocal expression that becomes the local action \eqref{eq:temporal2} in the infinite susceptibility limit, $\chi\to\infty$, for frequencies $\omega\gg\sigma k^2/\chi$; as for the Brownian particle, the limits $\chi\to\infty$ and $\omega\to0$ do not commute.

We can also promote the time-independent shift symmetry to full gauge invariance by restoring the temporal component of the gauge field in its invariant combination $B_0 \equiv A_0 + \partial_t \phi$. This yields a subset of the action of electrodynamics in a medium \cite{Landry:2022nog}
\be\label{eq:Maxwell_ohm_Aphi}
S = \int \ud^4 x \left(\epsilon F_{{\rm a} 0i}F_{0i} - {\kappa_{\rm B} \over 2} F_{{\rm a} ij} F_{ij}  + \chi B_{\rm a 0} B_0 - \sigma B_{{\rm a} i} \partial_t B_i + i {\sigma \over \beta} B_{{\rm a} i} B_{{\rm a} i} \right) \, ,
\ee
which is manifestly gauge invariant in both retarded and advanced sectors.\footnote{Note that there is an ambiguity in the way we restore gauge invariance in the first term, as it can either become $\epsilon \partial_t B_{{\rm a} i}\partial_t B_{i}$ or $\epsilon F_{{\rm a} 0i}F_{0i}$. Both are gauge invariant, and choosing to interpret $\epsilon$ as the dielectric constant gives the second option. The complete EFT has of course both terms (see sec.~\ref{sec:EM_medium}).} Integrating out the compensator leaves a non-local action even in the $\chi \rightarrow \infty$ limit 
\be\label{eq:temporal3}
\begin{aligned}
\int \frac{\ud\omega\, \ud^3k}{(2\pi)^4} \Bigg[ &\left( \epsilon - \frac{\sigma}{i\omega} \right) F_{{\rm a}0i}(-\omega,-\mathbf{k}) F_{0i}(\omega,\mathbf{k}) - \frac{\kappa_{\rm B}}{2} F_{{\rm a}ij}(-\omega,-\mathbf{k}) F_{ij}(\omega,\mathbf{k}) \\
&+ i \frac{\sigma}{\beta\omega^2} F_{{\rm a}i0}(-\omega,-\mathbf{k}) F_{{\rm a}i0}(\omega,\mathbf{k}) \Bigg] \,,
\end{aligned}
\ee
where $(i\omega)^{-1} F_{{\rm a }i0}(\omega) = \left( A_{{\rm a} i} + \tfrac{1}{ i\omega} i k_i A_{{\rm a}0} \right)$, and which becomes local upon fixing to the temporal gauge. Note that the effective shift of the dielectric constant $\epsilon\to\epsilon -\sigma/i\omega$ is the typical one for electromagnetism in matter \cite{Jackson:1998nia}; see sec.~\ref{sec:electromagnetism} for further details.




\subsection{The Brownian graviton} \label{subsec:brownian_graviton}

Our last example is graviton propagation in a dissipative medium. A minimal candidate action for this model that is invariant under the KMS metric transformation $g_{\rm a\mu \nu} \rightarrow g_{\rm a\mu \nu} + i \beta \, \partial_t g_{\mu \nu}$ with a local noise is
\be \label{eq:graviton_1}
S_{\rm SK} = {1\over 2} \int \ud^4 x \sqrt{-g} \left[ -  {1\over \kappa^2} g_{\rm a \mu \nu} (G^{\mu \nu} + \Lambda g^{\mu \nu})- \eta \, g_{\rm a}^{ij} \partial_t g_{ij} + i {\eta \over \beta } g_{\rm a}^{ij} g_{{\rm a} ij}\right] \, ,
\ee
where we neglected noise terms involving $g_{{\rm a}0\mu}$ to avoid introducing time derivatives of the lapse and shift, as we did for $A_0$ in sec.~\ref{subsec:ohmlaw}. Because of the explicit time derivative this action is understood as (partially) gauge-fixed, and for reasons similar to Maxwell theory we interpret the action as fixed in the synchronous gauge, where the lapse is set to one and the shift vector to zero,
\be \label{eq:syncrhronous}
\ud s^2 = -\ud t^2 + \gamma_{ij} \ud x^i \ud x^j \, .
\ee
The synchronous gauge is not a complete gauge fixing as there remain residual transformations that preserve the metric \eqref{eq:syncrhronous} and take the form
\begin{align} \label{eq:symmetries_thread1}
t &\rightarrow t + f(\boldsymbol{x}) \, , \\ \label{eq:symmetries_thread2}
x^i &\rightarrow \tilde{x}^i(\boldsymbol{x}) + \partial_j f \int^t \ud t' \gamma^{ij} \, .
\end{align}
Similarly, we impose the advanced gauge-fixing condition
\be
g_{\rm a 0 \nu} = 0 \, ,
\ee
which, in contrast to the temporal gauge of electrodynamics, is preserved only by the
residual retarded diffeomorphisms with $\partial_k f = 0$ because the advanced metric transforms under those as
\be
g_{{\rm a} 0 i} \rightarrow g_{{\rm a} 0 i} - g_{{\rm a} ij} \gamma^{jk} \partial_k f \, .  
\ee
Note that the same holds for spatial components of the metric or other tensors that can be understood as contractions using the orthogonal projector
\be \label{eq:projector_1}
\Delta^{\mu \nu} = g^{\mu \nu} + \delta^\mu_0 \delta^\nu_0 \, ,
\ee
and which do not behave as spatial tensors under the full group of residual diffeomorphisms with $\partial_i f \neq 0$. Therefore, the action becomes invariant only under the group of residual retarded diffeomorphisms which consist of constant time translations and arbitrary time-independent spatial diffeomorphisms
\be \label{eq:graviton_2}
S_{\rm SK} = {1\over 2} \int \ud^4 x \sqrt{\gamma} \,\left[ \gamma_{{\rm a} ij}  \left( - {1\over \kappa^2} G^{ij}  + p_0 \gamma^{ij} \right)- \eta \,  \gamma_{\rm a}^{ij} \partial_t \gamma_{ij}  +  i{\eta   \over \beta} \gamma_{{\rm a} ij} \gamma_{\rm a}^ {ij} \right]  \, ,
\ee
with no similar symmetry in the advanced sector, where $\gamma_{{\rm a}ij} \equiv
g_{{\rm a}ij}$ and $p_0 = - \Lambda/\kappa^2$. 
We continue by restoring advanced diffeomorphisms in the bulk. Besides advanced diffeomorphisms we want to restore the full group of residual retarded diffeomorphisms which are broken down to the subgroup that preserves the advanced gauge-fixing condition. To achieve this, we add three compensator fields to absorb advanced diffeomorphisms with time-independent parameters $ \xi_{\rm a}^i (\boldsymbol{x})$, and a fourth field that compensates the change in the advanced metric due to a time diffeomorphism with $\partial_k f \neq 0$. These fields should appear in combinations invariant under the advanced counterpart of the residual retarded diffeomorphisms \eqref{eq:symmetries_thread1} and \eqref{eq:symmetries_thread2}, which are
\begin{align} \label{eq:Ca_ij}
C_{{\rm a} ij} &\equiv \gamma_{{\rm a} ij} + \partial_i X_{{\rm a} }^k \gamma_{jk} + \partial_j X_{{\rm a} }^k \gamma_{i k} + X_{{\rm a} }^k \partial_k \gamma_{ij} + X^0_{\rm a} \partial_t \gamma_{ij}  \, , \\ \label{eq:Ca_i0}
C_{{\rm a 0} i} &\equiv \gamma_{ij} \partial_t X^j_{\rm a} - \partial_i X^0_{\rm a} \, ,\\ \label{eq:Ca_00}
C_{\rm a 00} &\equiv -2 \partial_t X^0_{\rm a} \, .
\end{align}
These objects, more generally, represent the components of 
\be \label{eq:invariant_metric_combination}
C_{\rm a \mu \nu} \equiv g_{\rm a \mu \nu} + \mathcal{L}_{X_{\rm a}} g_{\mu \nu} \, ,
\ee
in the synchronous gauge (see sec.~\ref{subsec:gravity} for a more systematic formulation of dissipative gravity).

The retarded partners of the advanced Stueckelberg fields are related to residual physical diffeomorphisms with infinitesimal form 
\be \label{eq:X_transformation}
X^\mu \rightarrow X^\mu + \xi^\mu\, .
\ee
Since neither the coordinates nor the Stueckelberg fields transform as scalars under coordinate transformations, undifferentiated $X^\mu$ should appear in the scalar combination
\be \label{eq:invariant_combination_sigma}
\sigma^\mu \equiv x^\mu - X^\mu \, .
\ee
Applying the KMS transformation of the advanced Stueckelberg fields 
\be
X_{\rm a}^\mu \rightarrow X_{\rm a}^\mu + i \beta \, \partial_t X^\mu   \, , 
\ee
the invariant metric combination \eqref{eq:invariant_metric_combination} in the synchronous gauge transforms as 
\be
C_{{\rm a} \mu \nu} \rightarrow C_{{\rm a} \mu \nu} + i \mLbl g_{\mu \nu}  \, ,
\ee
where $\beta_{\ell}$ is a ``local'' thermal vector
\be \label{eq:thermal_vector1}
\beta^\mu_{\ell} \equiv \beta \,\partial_t (X^\mu + x^\mu) + \mathcal{O}(X^2) \, .
\ee
Under the transformation rule of \eqref{eq:X_transformation} and 
\be
\delta_0^\mu \rightarrow \delta_0^\mu - \partial_t \xi^\mu \, , 
\ee
we find that $\beta^\mu_\ell$ remains invariant under all residual diffeomorphisms. Therefore, the unit vector constructed from $\beta^\mu_{\ell}$ is the proper generalization of $\delta^\mu_0$ and can be used to define the projector to the orthogonal subspace by replacing $\delta^\mu_0 \to u^\mu$ in  \eqref{eq:projector_1}. It is given explicitly as
\be
u^\mu \equiv {\beta^\mu_{\ell} \over \beta_{\ell}} = \delta^\mu_0(1- \partial_t X^0) + \partial_t X^\mu \, , \qquad \beta_{\ell} \equiv \beta (1 + \partial_t X^0) \, ,
\ee
to first order in $X$.

To write the enlarged action with the four compensator fields we need to add a kinetic term for them plus other terms to ensure invariance under the KMS transformation. Although we can write the action in the synchronous gauge it is much easier to undo the gauge fixing and restore full diffeomorphism invariance. At each step we need to ensure that the unitary and dissipative parts transform appropriately under the KMS transformation. The Einstein term becomes $C_{\rm a \mu \nu} G^{\mu \nu}$, which under the KMS transformation shifts by the boundary term $2i \nabla_{\mu}(\beta_{\ell\nu} G^{\mu \nu})$. The dissipative part is written covariantly using the projector 
\be
{\eta \over \beta} C_{\rm a \mu \nu} \Delta^{\mu (\kappa}\Delta^{\lambda) \nu} \left(-\mLbl g_{\kappa \lambda} +  i C_{\rm a \kappa \lambda} \right) \, ,
\ee
and which is by construction KMS invariant. The last piece is the kinetic term of the Stueckelberg fields which enters the action through their stress-energy tensor. As shown above, the local thermal vector $\beta^\mu_{\ell}$ contains time derivatives of $X^\mu$ and transforms as a vector under the residual diffeomorphisms of the synchronous gauge; we therefore construct the stress-energy tensor from it and its norm $\beta_{\ell}$.\footnote{One might expect ${\partial \sigma^\mu \over \partial t}$ to be a proper building block. However, under residual diffeomorphisms it transforms as ${\partial \sigma^\mu \over \partial \tilde{t}} = {\partial x^\nu \over \partial \tilde{t}} \partial_\nu \sigma^\mu$, which is not a tensor transformation law, because the derivative is taken with respect to the coordinate time, which is not a scalar. This suggests taking the derivative with respect to the scalar $\sigma^0$, which leads to the vector $\beta {\partial x^\mu \over \partial \sigma^0}$, equal to the local thermal vector \eqref{eq:thermal_vector1} to first order in $X$.}  The minimal choice  is then a perfect fluid stress-energy tensor 
\be
T^{\mu \nu}_{\rm perf} = \epsilon(\beta_{\ell}) u^\mu u^\nu + p(\beta_{\ell}) \Delta^{\mu \nu} \, ,
\ee
whose spatial part reduces to the term $p_0 \gamma^{ij}$ of eq.~\eqref{eq:graviton_2} at zeroth order in $X$, with $p_0 = p(\beta)$. Putting everything together, we arrive at the covariant action
\be \label{eq:graviton_diff_invariant}
S = {1 \over 2} \int \ud^4x \sqrt{-g} \left[ C_{{\rm a}\mu\nu} \left( -{1 \over \kappa^2}
G^{\mu\nu} + T^{\mu\nu}_{\rm perf} \right) + {\eta \over \beta} C_{{\rm a}\mu\nu} \Delta^{\mu(\kappa} \Delta^{\lambda)\nu} \left( -\mathcal{L}_{\beta_\ell} g_{\kappa\lambda} + i\, C_{{\rm a}\kappa\lambda} \right) \right] \,,
\ee
which, apart from the Einstein term, is a special case of the action for dissipative hydrodynamics \cite{Glorioso:2017fpd}, with the bulk viscosity fixed by $\eta$. 

In the synchronous gauge, to linear order in the retarded Stueckelberg fields, the stress-energy tensor has components
\be \label{eq:Tblocks}
T^{00}=\epsilon_0+\beta \,\partial_\beta\epsilon_0\,\partial_t X^0\, ,\qquad
T^{0i}=h_0\,\partial_t X^i\, ,\qquad
T^{ij}=\left(p_0-h_0\,\partial_t X^0\right)\gamma^{ij}\, ,
\ee
where $\epsilon_0$, $p_0$ and their derivatives are expanded around $X=0$ or $\beta_{\ell}=\beta$, $h_0\equiv\epsilon_0+p_0$, and the first law was used in $T^{ij}$. The action \eqref{eq:graviton_diff_invariant} becomes
\be \label{eq:graviton_3}
\begin{aligned}
S=\frac12 & \int\ud^4x\sqrt{\gamma}\,\Big[C_{{\rm a}ij}\Big(-\frac{1}{\kappa^2}G^{ij}+p_0\gamma^{ij}\Big) +2C_{{\rm a}0i}\Big(-\frac{1}{\kappa^2}G^{0i}+h_0\,\partial_t X^i\Big)  \\
& +C_{{\rm a}00}\Big(-\frac{1}{\kappa^2}G^{00}+\epsilon_0\Big)+\partial_t X^0\left(\beta\,\partial_\beta\epsilon_0\,C_{{\rm a}00}-h_0\,\gamma^{ij}C_{{\rm a}ij}\right) \\
&-2\eta\,\partial_t X^i\gamma^{jk}C_{{\rm a}0k}\,\partial_t\gamma_{ij}    -\eta\,C^{ij}_{\rm a}\Big[\left(1+\partial_t X^0\right)\partial_t\gamma_{ij} +\partial_t X^k\,\partial_k\gamma_{ij} \\
&+2\gamma_{jk}\,\partial_i\partial_t X^k  \Big] +i\frac{\eta}{\beta}\left(C_{{\rm a}ij}C^{ij}_{\rm a}+4\,\partial_t X^i\gamma^{jk}C_{{\rm a}0k}C_{{\rm a}ij}\right)\Big]\, ,
\end{aligned}
\ee
where the two terms with $\partial_t X^i\gamma^{jk}C_{{\rm a}0k}$ come from the mixed components of the projector.

As in the previous two sections, the Brownian action \eqref{eq:graviton_2} is recovered by integrating out the compensators. Each retarded Stueckelberg field enters \eqref{eq:graviton_3} linearly through its time derivative, so its integral produces a delta function. The retarded clock enters \eqref{eq:graviton_3} only through $\partial_t X^0$ and does not mix with $\partial_t X^i$ at this order, so its integral gives a delta function on
\be \label{eq:clockdelta}
-2\, \partial_\beta \epsilon_0\, \partial_t X^0_{\rm a} + \partial_\beta p_0\, \gamma^{ij} C_{{\rm a}ij} - {\eta \over \beta} C^{ij}_{\rm a}\, \partial_t \gamma_{ij} = 0 \,,
\ee
which is a first-order equation for $X^0_{\rm a}$ solved from the final time. The advanced time Stueckelberg vanishes when
\be \label{eq:clockcond}
h_0\, {\partial_\beta p_0 \over \partial_\beta \epsilon_0} \to 0 \,, \qquad \eta\, \omega \ll
\beta\, |\partial_\beta \epsilon_0| \,,
\ee
i.e.~for a medium whose enthalpy times squared sound speed is negligible and whose heat capacity is large compared with the temperature dependence of the viscous stress. 
Moreover, up to total derivatives, the terms containing $\partial_t X^i$ are 
\be
\int\ud^4x\sqrt{\gamma}\,h_0\,\partial_t X^i\,U_{{\rm a} i}\, ,
\label{eq:vterms}
\ee
with
\be \label{eq:Ueps}
U_{{\rm a}i} \equiv C_{{\rm a}0i} + {\eta \over h_0} \left[ {1 \over \sqrt{\gamma}} \partial_j \left( \sqrt{\gamma}\, C^{j}_{{\rm a}\,i} \right) - {1 \over 2} C^{jk}_{\rm a} \partial_i \gamma_{jk} - \gamma^{jk} C_{{\rm a}0k}\, \partial_t \gamma_{ij} + {2i \over \beta} \gamma^{jk} C_{{\rm a}0k} C_{{\rm a}ij} \right] \, .
\ee
The integral over $X^i$ gives $\partial_t(\sqrt{\gamma}\,U_{{\rm a} i})=0$ and since the advanced fields vanish at the final time,
\be
U_{{\rm a} i}=0\, .
\label{eq:deltarep}
\ee
All terms in the bracket of \eqref{eq:Ueps} are proportional to $\eta/h_0$ and drop for $\omega \gg \eta k^2/h_0$ and $\eta\, |\partial_t \gamma_{ij}| \ll h_0$, the counterpart of $\omega \gg \sigma k^2/\chi$ in sec.~\ref{subsec:ohmlaw}, leading to $C_{{\rm a}0i}=0$. From eq.~\eqref{eq:Ca_i0} the final-time condition sets $X^i_{\rm a}=0$, hence $C_{{\rm a}ij}=\gamma_{{\rm a}ij}$, and \eqref{eq:graviton_3} reduces to the Brownian form, i.e.~\eqref{eq:graviton_2}.

\section{$U(1)$ gauge theories in a thermal medium} \label{sec:electromagnetism}
In this section we provide a more thorough analysis of the Schwinger--Keldysh constructions of $U(1)$ gauge theories in a thermal medium, both in the normal and in the superconducting phase. The global versions of these theories are the $U(1)$ diffusion and superfluid hydrodynamic actions, respectively, which have been extensively studied in the context of SK hydrodynamics, see for example the reviews \cite{Liu:2018kfw,Delacretaz:2026owo} and references therein. Electromagnetism (EM) in a thermal medium is essentially the gauged version of these theories, thus we simply need to include external $U(1)$ gauge fields which we then make dynamical. Apart from being interesting in its own right, EM can act as a useful toy model for gravity. In particular, the Higgs phase of EM can act as a toy model for inflationary setups, since a spontaneously broken $U(1)$ symmetry shares many similarities with spontaneously broken time translations \cite{Hongo:2018ant,Salcedo:2024smn}; see sec.~\ref{sec:gravity} for more details.

The hydrodynamic actions are reviewed in secs.~\ref{sec:EM_medium} and \ref{sec:Superconductor}, following \cite{Crossley:2015evo} in order to keep this section self-contained, before proceeding to consider the gauged versions of these theories. We then demonstrate the emergence of relaxed $U(1)$ diffusion and of the pinned superfluid in secs.~\ref{sec:gapped diffusion} and \ref{sec:pinned superfluid}, and recover the standard formulations in secs.~\ref{sec:EM_matter_conv} and \ref{sec:pinned_superfluid_eoms}.

\subsection{Electromagnetism in a thermal medium with electric charges}\label{sec:EM_medium}
The Lagrangian of the hydrodynamic action of a theory with a conserved global $U(1)$ charge coupled to an external gauge field $A_\mu$ is given by \cite{Crossley:2015evo}
\begin{equation}\label{eq:action_diff_B}
\begin{aligned}
    \mathcal{L}=&\,g B_{{\rm a}0} B_{0} + h B_{{\rm a}0} \partial_i \partial_t B_{i}+ u \partial_i B_{{\rm a}i} B_{0} +v B_{{\rm a}i} \partial_t B_{i} + \frac{w}{2} F_{{\rm a}ij}F_{ij}\\
    &+\frac{i}{2} a B_{{\rm a}0}^2 +\frac{i}{2} b B_{{\rm a}i}^2 +\frac{i}{2} c(\partial_i B_{{\rm a}i})^2 +i f  B_{{\rm a}0} \partial_i B_{{\rm a}i}\,,
\end{aligned}
\end{equation}
at quadratic order in the fields, to all orders in derivatives. Here we are using the notation of sec.~\ref{subsec:ohmlaw}, with $B_\mu$ denoting the gauge-invariant combination
\be\label{eq:diff_B_def}
B_\mu = A_\mu +\partial_\mu \phi
\ee
of the external gauge field $A_\mu$ and the dynamical scalar field $\phi$. The coefficients in \eqref{eq:action_diff_B} denote differential operators acting on the second factor of each term; in Fourier space they can be expanded in terms of $\omega$ and $k$, subject to rotational invariance. Note that this action breaks Lorentz invariance due to the finite temperature of the environment. Furthermore, it obeys the so-called ``chemical shift symmetry'', which shifts the retarded fields as
\begin{equation}\label{eq:diff_chemical_shifts}
    B_{i}\to B_{i } + \partial_i\lambda(\mathbf{x})\,,
\end{equation}
while keeping the advanced fields invariant. This symmetry ensures that the fluid is in its normal phase, describing one diffusive degree of freedom.

In a thermal state with inverse temperature $\beta$, the action \eqref{eq:action_diff_B} should satisfy the \textit{local KMS} conditions\footnote{Note that often it is simpler to implement the KMS conditions in the form of the \textit{dynamical KMS} symmetry \cite{Glorioso:2017fpd,Liu:2018kfw}, especially if we are working order by order in derivatives.}
\begin{equation}\label{eq:diff_localKMS_sc}
    \begin{aligned}
        a&=-\frac{i}{2}C_\omega (g-g^*)\,,  
        &&\tilde{b}=-\frac{\omega}{2}C_\omega (v+v^*)\,,\\
        c&=\frac{i}{2}C_\omega (w-w^*)\,,   &&f=-\frac{1}{2}C_\omega (\omega h - i u^*)\,,
    \end{aligned}
\end{equation}
where we defined
\begin{equation}
\tilde{b}\equiv b+k^2c\,, \qquad\qquad C_\omega\equiv\coth\left(\frac{\beta\omega}{2}\right)\,,
\end{equation} for convenience. Note here that for small $\omega$, $C_\omega=2/(\beta\omega)+\mathcal{O}(\omega)$. Additionally, one should impose the Onsager relations, which originate from microscopic time-reversal invariance of the underlying theory. These lead to the separate set of conditions 
\begin{equation}\label{eq:Onsager_diff}
    \omega h = -i u\,, \qquad \qquad f=-f^*\,.
\end{equation}
In hydrodynamics, the action \eqref{eq:action_diff_B} describes a purely diffusive mode.

In order to describe a $U(1)$ gauge theory at finite temperature, we now take this action and make the $A_\mu$ fields dynamical \cite{Landry:2022nog}, which of course changes the number and nature of the degrees of freedom. Since the action is by construction gauge invariant, the integration over $\phi$ in the path integral is trivial. In other words, while in the global hydrodynamic theory $\phi$ was the only physical dynamical mode, in the gauge theory it can be viewed as a purely gauge mode. This means that we can simply set $\phi=0$, and work with the action in the unitary gauge, 
\begin{equation}\label{eq:action_diff}
\begin{aligned}
    \mathcal{L}=&g A_{{\rm a}0} A_{0} + h A_{{\rm a}0} \partial_i \partial_t A_{i}+ u \partial_i A_{{\rm a}i} A_{0} +v A_{{\rm a}i} \partial_t A_{i} + \frac{w}{2} F_{{\rm a}ij}F_{ij}\\
    &+\frac{i}{2} a A_{{\rm a}0}^2 +\frac{i}{2} b A_{{\rm a}i}^2 +\frac{i}{2} c(\partial_i A_{{\rm a}i})^2 +i f  A_{{\rm a}0} \partial_i A_{{\rm a}i}\,,
\end{aligned}
\end{equation}
when analyzing the equations of motion and dispersion relations. Note that in this gauge-fixed version of the theory we have exhausted all the gauge freedom, and thus the action is not manifestly invariant under the full (retarded and advanced) $U(1)$ gauge symmetries
\begin{equation}\label{eq:diff_full_gauge}
    A_{\mu}\to A_{\mu} + \partial_\mu\lambda(x)\,.
\end{equation}
However, it is still invariant under the residual chemical shift symmetry \eqref{eq:diff_chemical_shifts}.

We expand the differential operators in \eqref{eq:action_diff} to leading order in derivatives as\footnote{Note that in \eqref{eq:guvw_em_exp} we have equated certain subleading coefficients in the expansion of the differential operators $g,h$ and $v$. This slightly restrictive assumption was made so that the theory reduces to the usual Maxwell theory in the limit of zero temperature, where the dissipative effects disappear. One can show that keeping these subleading terms distinct leads to the same qualitative results to second order in derivatives, up to a redefinition of $\chi$.\label{ft:diffvsEM}}
\begin{equation}\label{eq:guvw_em_exp}
\begin{aligned}
    g&= \chi +\epsilon k^2 +\dots\,, &&u=i\omega h=i\epsilon\omega +\dots\,,\\
    v&=-\sigma+i\epsilon\omega +\dots\,, &&w = -\kappa_{\rm B} +\dots\,,
\end{aligned}
\end{equation}
where we have also imposed the Onsager relations \eqref{eq:Onsager_diff}. The notation was chosen with the hindsight that we can identify $\epsilon$ with the electric permittivity, $\kappa_{\rm B}$ with the inverse magnetic permeability, and $\chi$ and $\sigma$ with the susceptibility and conductivity of the free electric charges, as will be more explicitly shown in sec.~\ref{sec:EM_matter_conv}. At this point, let us also define the combinations
\begin{equation}\label{diff:DmG_def}
    D \equiv \frac{\sigma}{\chi}\,, \qquad\qquad m_{\rm D}^2 \equiv \frac{\chi}{\epsilon}\,, \qquad\qquad  \Gamma \equiv \frac{\sigma}{\epsilon} = Dm_{\rm D}^2\,,
\end{equation}
for convenience. Now, the action \eqref{eq:action_diff} can be written in the form 
\be\label{eq:action_EM}
\mathcal{L}_{\rm EM} = \epsilon F_{{\rm a} 0i}F_{0i} - {\kappa_{\rm B} \over 2} F_{{\rm a} ij} F_{ij}  + \chi A_{\rm a 0} A_0 - \sigma A_{{\rm a} i} \partial_t A_i + i {\sigma \over \beta} A_{{\rm a} i}^2 \, ,
\ee
to leading order in derivatives, which we derived in an alternative way in sec.~\ref{subsec:ohmlaw}, see \eqref{eq:Maxwell_ohm_Aphi}. We stress once again that this action is only invariant under the chemical shift symmetry
\begin{equation}\label{eq:diff_chemical_shifts2}
    A_{i}\to A_{i } + \partial_i\lambda(\mathbf{x})\,,
\end{equation}
originating from \eqref{eq:diff_chemical_shifts}.


In the gauge theory, the equations of motion from \eqref{eq:action_diff} in the physical sector (after setting all the stochastic fields to zero) take the following form
\begin{subequations}\label{eq:eoms_diff}
    \begin{align}
        g A_0 + h\partial_i \partial_t A_{i}&=0\,,\\
        w \partial_j F_{ij}  -u \partial_i A_{0} +v \partial_t A_{i} &=0\,.
    \end{align}
\end{subequations}
This is simply the statement that the $U(1)$ current vanishes on-shell
\be\label{eq:eoms_diff_current}
J_{\rm U(1)}^\mu \equiv \frac{\partial \mathcal{L}_{\rm EM}}{\partial A_{\rm a \mu}} =0\,,
\ee
since we are dealing with a gauge theory. Had we retained the gauge mode $\phi$ as a dynamical degree of freedom in our description, we would also get the current conservation equation
\be\label{eq:eoms_diff_phi}
        \partial_\mu J_{\rm U(1)}^\mu = g \partial_t B_0 + h\partial_i \partial_t^2B_{i} -u \partial_i^2 B_{0} +v \partial_i\partial_t B_{i} =0\,.
\ee
In hydrodynamics this is the only dynamical information we have for the system, while here it is simply a consequence of \eqref{eq:eoms_diff}.

Separating the longitudinal and transverse modes
\begin{equation}\label{eq:tr-long}
    A_i=A_i^{\rm T}+\partial_i A_{\rm L}\,, \qquad \partial_i A^{\rm T}_i=0\,,
\end{equation}
we get, for each transverse polarization, the dispersion relations
\begin{equation}\label{eq:diff_tr}
    -i\omega v(\omega,k) +k^2 w(\omega,k)=0\,,
\end{equation}
while in the longitudinal sector we obtain
\begin{equation}\label{eq:diff_long}
    -i\omega [g(\omega,k)v(\omega,k) -i\omega k^2 h(\omega,k)^2]=0\,.
\end{equation}
The extra root $\omega=0$ is the static longitudinal mode generated by the residual
shift \eqref{eq:diff_chemical_shifts2}, not an additional propagating excitation.

Now, using the expansions \eqref{eq:guvw_em_exp}, the transverse dispersion relations \eqref{eq:diff_tr} become
\begin{equation}\label{eq:diff_tr_pd}
    \omega=-\frac{i}{2}\Gamma \pm \sqrt{\frac{\kappa_{\rm B}}{\epsilon}k^2-\frac{\Gamma^2}{4}}\,,
\end{equation}
where we used the notation in \eqref{diff:DmG_def}. These modes reduce to the propagating transverse photons above the overdamping threshold, but turn into two purely damped modes at sufficiently small $k$, only one of which has a gap  
\begin{equation}
    \omega=-i\frac{\kappa_{\rm B}}{\sigma}k^2\,, \qquad \omega=-i \Gamma +i\frac{\kappa_{\rm B}}{\sigma}k^2\,.
\end{equation}
In the longitudinal sector \eqref{eq:diff_long} we find the mode
\begin{equation}\label{eq:diff_long_pd}
    \omega =  -i \Gamma -i D k^2\,.
\end{equation}
Thus ordinary charge diffusion is lifted to a Debye-screened Maxwell-relaxation mode, and this model indeed describes resistive electromagnetism in an incoherent conductor with mobile charge. 

Let us end this section by comparing with the open EM theory of \cite{Salcedo:2024nex}, which is recovered from the action \eqref{eq:action_diff} upon setting
\begin{equation}\label{eq:pajers_huvw}
    g = k^2 h\,, \qquad h =1 +\dots\,, \qquad u = v = i\omega -\gamma_2+\dots \,, \qquad w =
\gamma_3+\dots\,,
\end{equation}
while the noise part is unrestricted, since thermal equilibrium is not assumed and thus the KMS conditions \eqref{eq:diff_localKMS_sc} are not imposed. This model obeys by construction the full gauge invariance \eqref{eq:diff_full_gauge} in the retarded sector (instead of only \eqref{eq:diff_chemical_shifts2}), and a ``deformed gauge invariance'' in the advanced sector. Note also that it does not obey the Onsager relations \eqref{eq:Onsager_diff}, which means that it does not originate from a microscopically time-reversal invariant theory. In fact, thermal equilibrium is incompatible with a non-zero $\gamma_2$ in $u$, since it spoils locality and positivity of the noise sector: indeed, we can see from \eqref{eq:diff_localKMS_sc} that $\gamma_2\neq0$ would lead to a non-local $f$ for small $\omega$, but also that one of the positivity conditions of \eqref{eq:action_diff} takes the form
\begin{equation} \label{eq:identity_deformed}
     \det \left(\begin{array}{cc}
		 a & ik f\\
         -i k f^*& \tilde{b}
	\end{array}\right) =-\frac{k^2}{4}C_\omega^2 |\gamma_2|^2\geq 0\,,
\end{equation}
which is only satisfied for $\gamma_2=0$, as an equality.



Note that the transverse sector of that theory is identical to ours. In the longitudinal sector, however, the determinant $-i\omega\,(g v - k^2 h u)$, which is \eqref{eq:diff_long} before \eqref{eq:Onsager_diff} is imposed, vanishes identically, and so there are no dynamical solutions.



\subsubsection{Emergent relaxed $U(1)$ charge diffusion} \label{sec:gapped diffusion}

In the previous section we saw that the transverse and longitudinal modes decouple from each other. In the transverse sector we obtain the standard transverse dissipative photon polarizations, while the longitudinal sector describes gapped $U(1)$ charge diffusion. Actually, such SK actions have been written down in the context of hydrodynamics with weakly explicitly broken symmetries \cite{Delacretaz:2021qqu,Baggioli:2023tlc,Hongo:2024brb,Akyuz:2025bco}. It is then natural to expect that relaxed $U(1)$ hydrodynamics will emerge in the longitudinal sector of EM in a thermal medium by integrating out the photon; here we show precisely how this happens, at the level of the action.

For convenience, let us reinstate the scalar field $\phi$ in \eqref{eq:action_diff}, and define the gauge invariant combinations
\be\label{eq:mathcalAphi_def}
\mathcal{A} \equiv A_{0} -\partial_t A_{\rm L}\,, \qquad\qquad \varphi\equiv \phi +A_{\rm L}\,,
\ee
where $A_{\rm L}$ is the longitudinal component of the gauge field, see \eqref{eq:tr-long}. Note that, as discussed around \eqref{eq:action_diff}, we are not adding any physical degrees of freedom; we are simply trading the description in terms of $A_{0},A_{\rm L}$ for a description in terms of $\mathcal{A},\varphi$. The action \eqref{eq:action_EM} then indeed splits into transverse and longitudinal parts as
\be\label{eq:diff_tr-long_dec}
\mathcal{L}_{\rm EM} = \mathcal{L}_{\rm EM}^{\rm T} [A^{\rm T}] + \mathcal{L}_{\rm EM}^{\rm L} [\mathcal{A},\varphi]\,.
\ee
The transverse action is
\be\label{eq:trans_sep}
\mathcal{L}_{\rm EM}^{\rm T} =\epsilon \partial_t A^{\rm T}_{\mathrm{a}i} \partial_t A^{\rm T}_{i} -\frac{\kappa_{\rm B}}{2} F^{\rm T}_{\mathrm{a}ij} F^{\rm T}_{ij} -\sigma A^{\rm T}_{\mathrm{a}i} \partial_t A^{\rm T}_{i} +i {\sigma \over \beta} A^{\rm T}_{\mathrm{a}i} A^{\rm T}_{\mathrm{a}i}\,,
\ee
and the longitudinal one is
\be\label{eq:long_sep}
\mathcal{L}_{\rm EM}^{\rm L} = \epsilon\, \partial_i \mathcal{A}_{\mathrm{a}} \partial_i \mathcal{A} +\chi\, (\mathcal{A}_{\mathrm{a}}+\partial_t\varphi_{\mathrm{a}})(\mathcal{A}+\partial_t\varphi) -\sigma \partial_i \varphi_{\mathrm{a}} \partial_i \partial_t\varphi +i {\sigma \over \beta} (\partial_i \varphi_{\mathrm{a}})^2\,.
\ee
Of course both actions are separately KMS invariant, but note that there are no $\mathcal{A}_{\rm a}^2$ terms.

Recall that in sec.~\ref{subsec:ohmlaw}, after motivating the action \eqref{eq:action_EM}, we integrated out the compensator field $\phi$ and derived the non-local action in terms of the gauge field $A_\mu$, see for example eq.~\eqref{eq:temporal3}. Here instead, we are interested in the dynamics of the medium, after integrating out the $U(1)$ gauge field and deriving a description purely in terms of $\varphi$. Since $\mathcal{A}$ enters the action without time derivatives this procedure is very easy: we simply solve the equation of motion for $\mathcal{A}$,
\be
(\chi+\epsilon k^2) \mathcal{A} +\chi \partial_t\varphi =0\,,
\ee
in both the retarded and advanced sectors, and substitute the solution back in the action \eqref{eq:long_sep}. This way, we obtain
\be\label{eq:L_pseudodiff}
\mathcal{L}_{\rm EM}^{\rm L} =\chi_{\rm C}(k) \partial_t\varphi_{\mathrm{a}}\partial_t\varphi -\sigma k^2 \varphi_{\mathrm{a}} \partial_t\varphi +i {\sigma \over \beta} k^2\varphi_{\mathrm{a}}^2\,,
\ee
where
\be
\chi_{\rm C}(k) \equiv \frac{\chi \epsilon k^2}{\chi+\epsilon k^2} = \frac{\chi k^2}{k^2+m_{\rm D}^2}\,.
\ee
As expected, the physical equation of motion from \eqref{eq:L_pseudodiff} is the $U(1)$ charge non-conservation equation
\be\label{eq:non-cons_eq_diff}
\partial_t^2\varphi +(\Gamma +Dk^2)\partial_t\varphi =0\,,
\ee
where in the above we have used the identifications \eqref{diff:DmG_def}. Indeed, a simple field redefinition $\vartheta = \sqrt{\frac{k^2}{k^2+m_{\rm D}^2}}\varphi$ brings \eqref{eq:L_pseudodiff} to the more conventional form
\be\label{eq:L_pseudodiff2}
\mathcal{L}_{\rm EM}^{\rm L} =\chi \partial_t\vartheta_{\mathrm{a}}\partial_t\vartheta -\sigma \partial_i\vartheta_{\mathrm{a}} \partial_i\partial_t\vartheta -\Gamma\chi \vartheta_{\mathrm{a}}\partial_t\vartheta +i {\sigma \over \beta} (\partial_i\vartheta_{\mathrm{a}})^2 +i {\Gamma \over \beta}\chi \vartheta_{\mathrm{a}}^2\,,
\ee
familiar from the construction of relaxed $U(1)$ hydrodynamics \cite{Delacretaz:2021qqu,Baggioli:2023tlc}. The basic idea in these setups is that there exist defect operators which spoil charge conservation in the system, but which overlap with the low-energy degrees of freedom in the hydrodynamic regime and thus admit a constitutive expansion in terms of the latter. The leading term in this expansion is precisely $\Gamma\partial_t\varphi$ in \eqref{eq:non-cons_eq_diff} or $\Gamma\partial_t\vartheta$ in \eqref{eq:L_pseudodiff2}. These arguments provide a general motivation for the action \eqref{eq:L_pseudodiff2}, while remaining agnostic about the microscopic mechanism of charge relaxation. In our model, however, we know exactly how it arises: it comes from the coupling to the (light) gauge field sector. Of course, thermal equilibrium, in the form of the KMS conditions, is consistent with these constructions.

As a final comment, it is intriguing to note the striking similarity between the action in the form of \eqref{eq:L_pseudodiff} and the action of $U(1)$ diffusion with an exactly conserved charge; in fact, the only difference is that now the coefficient of the first term becomes wavelength dependent, $\chi\to\chi_{\rm C}(k)$. This non-locality in the susceptibility introduces a finite correlation length $1/m_{\rm D}$, with $m_{\rm D}\equiv\sqrt{\chi\over\epsilon}$, in accordance with the expectations from \cite{Kaplanek:2025moq}, and it can also be identified with the Debye screening length in the current model of electrodynamics with free electric charges.


\subsubsection{Recovering the standard formulation of EM in matter}\label{sec:EM_matter_conv}

In sec.~\ref{sec:EM_medium} we started from the hydrodynamic action of a theory with a globally conserved $U(1)$ charge, and by making the gauge fields dynamical, we obtained the theory of hot electromagnetism in a medium with free electric charges. Of course, the latter theory is conventionally formulated at the level of Maxwell's equations
\begin{equation}\label{eq:Maxwell_matter_conv}
\nabla \cdot \mathbf{D} = \rho\,, \qquad\qquad  -\partial_t \mathbf{D} +\nabla \times \mathbf{H} = \mathbf{J}\,,
\end{equation}
where $\mathbf{D} = \epsilon \, \mathbf{E}$ and $\mathbf{H} = \kappa_{\rm B} \mathbf{B}$ in terms of the electric and magnetic fields, see for example \cite{Jackson:1998nia,Tong_2025} for some standard treatments and \cite{Armas:2018zbe} for a modern discussion. We will be interested in regimes where the medium charges and current, $\rho$ and $\mathbf{J}$, admit a hydrodynamic constitutive expansion.

We can make contact with this more conventional description by identifying the $A_0$ component of the gauge field with the charge density $n$ (or equivalently the chemical potential $\mu$) of the medium
\begin{equation}\label{eq:chemical_potential_def}
    \mu \equiv n/\chi\equiv A_{0} \quad\Rightarrow\quad \partial_t A_{i} = -E_i +\partial_i\mu \,,
\end{equation}
and writing the action \eqref{eq:action_EM} in the form\footnote{As mentioned also in footnote \ref{ft:diffvsEM}, the same qualitative results would follow from using the slightly more general action \eqref{eq:action_diff}.}
\be\label{eq:action_diff_mu}
\mathcal{L}_{\rm EM} = -\epsilon F_{{\rm a} 0i}E_{i} - {\kappa_{\rm B} \over 2} F_{{\rm a} ij} F_{ij}  + \chi A_{\rm a 0} \, \mu - \sigma A_{{\rm a} i} (\partial_i\mu - E_i) + i {\sigma \over \beta} A_{{\rm a} i}^2 \,.
\ee
Then, the equations of motion \eqref{eq:eoms_diff} take the form
\begin{subequations}\label{eq:eoms_diff_mu}
    \begin{align}
        \epsilon \partial_i E_{i} &=\chi \, \mu\,,\\
        \kappa_{\rm B} \partial_j F_{ij} - \epsilon \partial_t E_{i} &= \sigma (E_i - \partial_i\mu)\,,
    \end{align}
\end{subequations}
which are of the usual form \eqref{eq:Maxwell_matter_conv} if we identify the medium current
\begin{equation}
    J^0= \chi \mu \,, \qquad\qquad J^i= \sigma (E_i - \partial_i\mu) \,.
\end{equation}
In hydrodynamics with a globally conserved $U(1)$ charge, the electric field in $J^i$ is a contact term; however, now it encodes the coupling to the dynamical gauge field. We can separate the contributions by defining the modified current
\begin{equation}\label{eq:modJ_def}
    \hat{J}^0= \chi \mu \,, \qquad\qquad \hat{J}^i= -\sigma \partial_i \mu \,.
\end{equation}
As explained in sec.~\ref{sec:gapped diffusion}, we expect this current to be non-conserved, and to lead to a pseudo-diffusive mode, in contrast to usual hydrodynamics. We can see this here at the level of the equations of motion by taking the divergence of the second of \eqref{eq:eoms_diff_mu} and using the first, which implies
\be
\partial_t \hat{J}^0 +\partial_i \hat{J}^i = -\sigma \partial_i E_i\,.
\ee
We stress again that the same equation appears in hydrodynamics as the equation of motion of $\phi$, see \eqref{eq:eoms_diff_phi}, with the right-hand side being a contact term. Here $E_i$ is dynamical, and, using \eqref{eq:eoms_diff_mu} again, we can write the above as a non-conservation equation
\be\label{eq:non-cons_eq}
\partial_t \hat{J}^0 +\partial_i \hat{J}^i = -\Gamma \hat{J}^0\,,
\ee
with $\Gamma$ as in \eqref{diff:DmG_def}, which is the equation of motion \eqref{eq:non-cons_eq_diff} we previously derived by integrating out $\mathcal{A}$.

Let us end this section by explaining how to take the decoupling limit of EM in a thermal medium, which is the limit in which the matter degrees of freedom decouple from the $U(1)$ gauge field degrees of freedom. Note that this is different from integrating out the gauge field as in sec.~\ref{sec:gapped diffusion}, since in that case we are still encoding its effects on the matter sector. Since the degrees of freedom completely decouple in the decoupling limit, we expect that the longitudinal sector will simply describe normal $U(1)$ charge diffusion. Indeed, we can observe this by considering 
\be\label{eq:dec_limit}
A_\mu\to e A_\mu\,, \qquad \epsilon =\frac{\epsilon_0}{e^2}\,,\qquad \kappa_{\rm B} =\frac{\kappa_{{\rm B}0}}{e^2}\,,
\ee
and sending $e\to0$, while keeping all other parameters constant. The transverse and longitudinal sectors are of course still decoupled as in \eqref{eq:diff_tr-long_dec}. Taking the limit \eqref{eq:dec_limit}, the corresponding actions reduce to 
\be\label{eq:trans_sep_dec}
\mathcal{L}_{\rm EM}^{\rm T} =\epsilon_0 \partial_t A^{\rm T}_{\mathrm{a}i} \partial_t A^{\rm T}_{i}
-{\kappa_{{\rm B}0} \over 2} F^{\rm T}_{\mathrm{a}ij} F^{\rm T}_{ij}\,,
\ee
and
\be\label{eq:long_sep_dec}
\mathcal{L}_{\rm EM}^{\rm L} = \chi \partial_t\varphi_{\mathrm{a}}\partial_t\varphi -\sigma k^2 \varphi_{\mathrm{a}} \partial_t\varphi +i {\sigma \over \beta} k^2\varphi_{\mathrm{a}}^2\,,
\ee
after also integrating out $\mathcal{A}$. We can thus immediately see that the transverse photon modes are now undamped,
\be\label{eq:trans_gapless_dec}
\omega = \pm \sqrt{\frac{\kappa_{\rm B}}{\epsilon}} k\,,
\ee
and that the longitudinal mode is strictly diffusive
\be
    \omega = -iD k^2\,.
\ee
This can also be seen directly by taking the decoupling limit \eqref{eq:dec_limit} of the modes \eqref{eq:diff_tr_pd} and \eqref{eq:diff_long_pd}.

\subsection{Superconductor in a thermal medium}\label{sec:Superconductor}
The analysis of electromagnetism in sec.~\ref{sec:EM_medium} set the stage for the generalization to the case of a $U(1)$ superconductor in a thermal medium, which we now turn to in this section. Now, the system is in its Higgs phase, i.e.~the $U(1)$ gauge symmetry is spontaneously broken and thus the photon acquires a mass, which has the important physical consequence that the gauge field modes have a finite London penetration depth, and which is the origin of the Meissner effect. Let us now describe how to write down the Schwinger--Keldysh action of the finite-temperature, dissipative superconductor, and derive the dispersion relations of the damped propagating modes.

As before, the starting point is the global version of the theory; this is nothing but the action for a $U(1)$ superfluid (see for example \cite{Delacretaz:2021qqu})
\begin{equation}\label{eq:action_superfluid_B}
\begin{aligned}
    \mathcal{L} &=g B_{{\rm a}0} B_{0} + h B_{{\rm a}0} \partial_i  B_{i}+ u \partial_i B_{{\rm a}i} B_{0} +v B_{{\rm a}i} B_{i} + \frac{w}{2} F_{{\rm a}ij}F_{ij}\\
    &+\frac{i}{2} a B_{{\rm a}0}^2 +\frac{i}{2} b B_{{\rm a}i}^2 +\frac{i}{2} c(\partial_i B_{{\rm a}i})^2 +i f  B_{{\rm a}0} \partial_i B_{{\rm a}i}\,,
\end{aligned}
\end{equation}
which is simply the action \eqref{eq:action_diff_B} without imposing the chemical shifts \eqref{eq:diff_chemical_shifts}; indeed, $B_i$ now appears without time derivatives in \eqref{eq:action_superfluid_B}. As argued in \cite{Liu:2018kfw}, this is enough to ensure that the system is in its ordered phase. The local KMS conditions now take the form
\begin{equation}\label{eq:localKMS_superfluid}
    \begin{aligned}
        a&=-\frac{i}{2}C_\omega (g-g^*)\,,  
        &&\tilde{b}=-\frac{i}{2}C_\omega (v-v^*)\,,\\
        c&=\frac{i}{2}C_\omega (w-w^*)\,,   &&f=-\frac{i}{2}C_\omega (h-u^*)\,,
    \end{aligned}
\end{equation}
and the Onsager relations become
\begin{equation}\label{eq:Onsager_superfluid}
    h = -u\,.
\end{equation}

As before, the gauged version of the superfluid is obtained by making the gauge field $A_\mu$ in \eqref{eq:action_superfluid_B} dynamical, and setting $\phi=0$, \cite{Landry:2022nog}. Furthermore, we expand the differential operators as\footnote{ Note that we have equated certain higher order coefficients in \eqref{eq:guvw_superconductor_exp} as well, as explained previously in footnote \ref{ft:diffvsEM}.}
\begin{align}\label{eq:guvw_superconductor_exp}
     g&= \tilde{\chi} +k^2 \tilde{\epsilon} \,, \quad  u=-h = i\omega\tilde{\epsilon} \,, \quad v =\tilde{f}_{\rm s} +\omega^2\tilde{\epsilon}\,,\nonumber\\
    \tilde{\chi}&\equiv \chi +i\alpha\omega  \,, \quad \tilde{\epsilon}\equiv \epsilon +i\eta_{\rm E}\omega\,, \quad \tilde{f}_{\rm s} \equiv -f_{\rm s}+i\sigma\omega\,,\nonumber\\
    w &= -\kappa_{\rm B}\,,
\end{align}
and we also define 
\begin{equation} \label{eq:constants_sc}
    c_{\rm s}^2\equiv\frac{f_{\rm s}}{\chi}\,,\qquad \omega_{\rm p}^2 \equiv \frac{f_{\rm s}}{\epsilon}\,,\qquad  D_\phi\equiv \frac{\alpha f_{\rm s}}{\chi^2}\,,\qquad \tilde{\Gamma}\equiv \frac{\eta_{\rm E} f_{\rm s}}{\epsilon^2}\,,
\end{equation}
alongside the definitions \eqref{diff:DmG_def}. The notation is suggestive of the superfluid origin: $c_{\rm s}$ is the superfluid (second) sound velocity and $D_\phi$ is the Goldstone diffusivity, while $\omega_{\rm p}$ is the plasmon frequency.\footnote{Curiously, we will see in sec.~\ref{sec:pinned superfluid} that in the pinned superfluid action which emerges from \eqref{eq:action_superconductor}, the roles of charge and Goldstone diffusivities, $D$ and $D_\phi$, are exchanged, as are $\Gamma$ and $\tilde{\Gamma}$. Of course these terms get their physical meaning only after finding out the physical predictions of the system, and indeed we see for example in \eqref{eq:superfluid_long_pd} that they enter in identical fashion.} Finally, $\eta_{\rm E}$ multiplies a dissipative, higher-time-derivative term. In principle, this also enters the EM theory in the expansion \eqref{eq:guvw_em_exp}, but it can be shown a posteriori that it leads to higher-derivative effects in the physical predictions of the previous sections.

The superconductor Lagrangian in the unitary gauge takes the form
\begin{equation}\label{eq:action_superconductor}
    \mathcal{L}_{\rm S}= \tilde{\epsilon} F_{{\rm a} 0i}F_{0i} - {\kappa_{\rm B} \over 2} F_{{\rm a} ij} F_{ij} + \tilde{\chi}A_{{\rm a}0} A_0 + \tilde{f}_{\rm s} A_{{\rm a}i} A_{i}  + {i \over \beta} \left( \alpha A_{{\rm a}0}^2 + \sigma A_{{\rm a}i}^2 + \eta_{\rm E} F_{{\rm a}0i} F_{{\rm a}0i} \right) \, .
\end{equation}
Note that now there is no manifest gauge invariance at all, neither the full gauge symmetry \eqref{eq:diff_full_gauge} nor the reduced one \eqref{eq:diff_chemical_shifts2}.

The physical equations of motion derived from \eqref{eq:action_superfluid_B} are given by
\begin{subequations}\label{eq:eoms_superfluid}
    \begin{align}
        g A_0 + h\partial_i  A_{i}&=0\,,\\
        w \partial_j F_{ij}  -u \partial_i A_{0} +v A_{i} &=0\,,
    \end{align}
\end{subequations}
and splitting the modes into longitudinal and transverse, we get the dispersion relations
\begin{subequations}\label{eq:superfluid_long_dr}
    \begin{align}
       v(\omega,k)+k^2 w(\omega,k)&=0\,,\\
        g(\omega,k) v(\omega,k)  -k^2 h(\omega,k) u(\omega,k)&=0\,.\label{eq:superfluid_long_dr2}
    \end{align}
\end{subequations}
Obviously, if we had retained the gauge mode $\phi$ as a dynamical degree of freedom in our description, we would also get the $U(1)$ current conservation equation
\be\label{eq:eoms_superfluid_phi}
        \partial_\mu J_{\rm U(1)}^\mu = g \partial_t B_0 + h\partial_i \partial_t B_{i} -u \partial_i^2 B_{0} +v \partial_i B_{i}=0\,,
\ee
which now is a consequence of \eqref{eq:eoms_superfluid}. The current now includes a superconducting part; see sec.~\ref{sec:pinned_superfluid_eoms} for more details.

Using the expansions \eqref{eq:guvw_superconductor_exp}, in the transverse sector we obtain the dispersion relation
\begin{equation}
    \epsilon \omega^2+ i \sigma \omega -f_{\rm s}-\kappa_{\rm B} k^2 +i\eta_{\rm E}\omega^3=0\,,
\end{equation}
with solution
\begin{equation}\label{eq:superfluid_tr_pd}
   \omega = \pm \omega_{\rm p} - {i \over 2} ( \Gamma+\tilde{\Gamma} ) \pm {\kappa_{\rm B} \over 2\epsilon\omega_{\rm p}} k^2 - {i\eta_{\rm E}\kappa_{\rm B} \over 2\epsilon^2} k^2\,,
\end{equation}
to order $\mathcal{O}(k^2)$ and to first order in $\sigma$ and $\eta_{\rm E}$, where $\Gamma$ was defined in \eqref{diff:DmG_def}. These are the two massive transverse photon polarizations, displaying the Meissner effect. In the absence of dissipation, $\sigma=\eta_{\rm E}=0$, we get a purely real dispersion relation.
In the longitudinal sector we obtain the dispersion relation
\begin{equation}\label{eq:superconductor_long_eom_dr}
    (\chi +i\alpha\omega +\epsilon k^2 +i\eta_{\rm E}\omega k^2)(-f_{\rm s}+i\sigma\omega+\epsilon\omega^2 +i\eta_{\rm E}\omega^3)+k^2(i\epsilon\omega -\eta_{\rm E}\omega^2)^2=0\,,
\end{equation}
with solutions, to first order in the dissipative coefficients,\footnote{We discard the usual spurious high-frequency pole generated by higher-time-derivative terms in the action \eqref{eq:superconductor_longitudinal_LL}, which can be thought of as originating from truncating the inverse propagator, as explained in \cite{Weinberg:2008hq}. In hydrodynamics this is consistent, since such poles are UV artifacts that lie outside the regime of validity of the theory \cite{Kovtun:2012rj}. In the gravitational setting such terms in the action can be understood as perturbative.}
\begin{equation}\label{eq:superfluid_long_pd_sqrt} 
\omega = \pm \sqrt{\omega_{\rm p}^2 +c_{\rm s}^2k^2} -{i \over 2}\left[\Gamma+\tilde{\Gamma}+(D+D_\phi) k^2\right]\,,
\end{equation}
or, expanding to order $\mathcal{O}(k^2)$, 
\begin{equation}\label{eq:superfluid_long_pd}
\omega = \pm \omega_{\rm p} -{i \over 2}(\Gamma+\tilde{\Gamma}) \pm {c_{\rm s}^2 \over 2\omega_{\rm p}}k^2 -{i \over 2}(D+D_\phi) k^2\,.
\end{equation}
The system now contains one extra degree of freedom: the Goldstone mode coming from the spontaneous breaking of the $U(1)$ symmetry. This combines with the medium degrees of freedom to form the superconductor longitudinal plasma mode \eqref{eq:superfluid_long_pd_sqrt}, with the same mass $\omega_{\rm p}$ as the transverse photons.


\subsubsection{Emergent pinned $U(1)$ pseudo-superfluid} \label{sec:pinned superfluid}

At this point, we observe that the longitudinal modes \eqref{eq:superfluid_long_pd} are those of a pinned $U(1)$ pseudo-superfluid \cite{Delacretaz:2021qqu,Armas:2021vku}. Note that this system contains two conceptually different relaxation-type effects: the usual $U(1)$ charge relaxation (hence the prefix ``pseudo-''), along with the explicit breaking of an emergent higher-form symmetry (called ``pinning'' terms, which are the ones responsible for the mass of the Goldstone mode); see \cite{Armas:2023tyx} for more details on the symmetry structure. Here, motivated by arguments analogous to the EM case, we show that we can derive precisely this theory by integrating out the photon degrees of freedom.

We now simply repeat what we did in sec.~\ref{sec:gapped diffusion} for the superconductor action \eqref{eq:action_superconductor}. Adopting the definitions \eqref{eq:mathcalAphi_def}, the action \eqref{eq:action_superconductor} splits again into transverse and longitudinal parts as
\be\label{eq:super_tr-long_dec}
\mathcal{L}_{\rm S} = \mathcal{L}_{\rm S}^{\rm T} [A^{\rm T}] + \mathcal{L}_{\rm S}^{\rm L} [\mathcal{A},\varphi]\,,
\ee
where the longitudinal action is
\begin{align}\label{eq:superconductor_longitudinal_LL}
\mathcal{L}^{\rm L}_{\rm S} &= \epsilon\, \partial_i \mathcal{A}_{\mathrm{a}} \partial_i \mathcal{A} -\eta_{\rm E}\, \partial_i \mathcal{A}_{\mathrm{a}} \partial_i \partial_t\mathcal{A} +\chi\, (\mathcal{A}_{\mathrm{a}}+\partial_t\varphi_{\mathrm{a}})(\mathcal{A}+\partial_t\varphi)  -\alpha\, (\mathcal{A}_{\mathrm{a}}+\partial_t\varphi_{\mathrm{a}})(\partial_t\mathcal{A}+\partial_t^2\varphi) \nonumber\\
&-f_{\rm s} \partial_i \varphi_{\mathrm{a}} \partial_i \varphi  -\sigma \partial_i \varphi_{\mathrm{a}} \partial_i \partial_t\varphi +i{\alpha \over \beta}(\mathcal{A}_{\mathrm{a}}+\partial_t\varphi_{\mathrm{a}})^2 +i{\sigma \over \beta} (\partial_i \varphi_{\mathrm{a}})^2 +i{\eta_{\rm E} \over \beta} (\partial_i \mathcal{A}_{\mathrm{a}})^2\,,
\end{align}
while the transverse part now is
\begin{align}
\mathcal{L}^{\rm T}_{\rm S} &=\epsilon \partial_t A^{\rm T}_{\mathrm{a}i} \partial_t A^{\rm T}_{i} -\eta_{\rm E} \partial_t A^{\rm T}_{\mathrm{a}i} \partial_t^2 A^{\rm T}_{i}-{\kappa_{\rm B} \over 2} F^{\rm T}_{\mathrm{a}ij} F^{\rm T}_{ij} -f_{\rm s} A^{\rm T}_{\mathrm{a}i} A^{\rm T}_{i} -\sigma A^{\rm T}_{\mathrm{a}i} \partial_t A^{\rm T}_{i} \nonumber\\
&+i{\sigma \over \beta} A^{\rm T}_{\mathrm{a}i} A^{\rm T}_{\mathrm{a}i} +i{\eta_{\rm E} \over \beta} (\partial_t A^{\rm T}_{\mathrm{a}i})^2\,.
\end{align}
Of course both sectors are separately KMS invariant, but now the longitudinal part, \eqref{eq:superconductor_longitudinal_LL}, contains $\mathcal{A}_{\mathrm{a}}^2$ terms, in contrast to \eqref{eq:long_sep}.

In order to integrate out the photon degrees of freedom, we first solve the equations of motion for $\mathcal{A}$ and $\mathcal{A}_{\mathrm{a}}$
\begin{align}
&(\chi+\epsilon k^2 -i\omega(\alpha+\eta_{\rm E} k^2))\mathcal{A}_{\mathrm{a}} +(\chi-i\omega\alpha) \partial_t\varphi_{\mathrm{a}} =0\,,\\
&(\chi+\epsilon k^2 +i\omega(\alpha+\eta_{\rm E} k^2))\mathcal{A} +(\chi+i\omega\alpha) \partial_t\varphi +{2i \over \beta} \left[(\alpha+\eta_{\rm E} k^2)\mathcal{A}_{\mathrm{a}} +\alpha\partial_t\varphi_{\mathrm{a}}\right] =0\,,
\end{align}
and redefine
\be
\sqrt{r_k}\varphi_{\mathrm{a}} =\left(1-i\omega b_k\right)\vartheta_{\mathrm{a}}\,, \qquad
\sqrt{r_k}\varphi =\vartheta +i{b_k \over \beta}\vartheta_{\mathrm{a}}\,,
\ee
where
\be
r_k\equiv\frac{k^2}{k^2+m_{\rm D}^2}\,,\qquad b_k\equiv \frac{\sigma}{f_{\rm s}}-\frac{\alpha}{\chi} r_k -\frac{\eta_{\rm E}}{\epsilon}(1-r_k)\,, 
\ee
to first order in the dissipative coefficients. Substituting back in the action \eqref{eq:superconductor_longitudinal_LL} leads to the conventional form \cite{Delacretaz:2021qqu,Baggioli:2023tlc}
\begin{align}\label{eq:L_pinned_superfluid2}
\mathcal{L}^{\rm L}_{\rm S} &=\chi \left[\partial_t\vartheta_{\mathrm{a}}\partial_t\vartheta -c_{\rm s}^2 \partial_i\vartheta_{\mathrm{a}} \partial_i\vartheta -\omega_{\rm p}^2 \vartheta_{\mathrm{a}} \vartheta - D_\phi \partial_i\vartheta_{\mathrm{a}}\partial_i\partial_t\vartheta -{D \over c_{\rm s}^2} \partial_t\vartheta_{\mathrm{a}} \partial_t^2\vartheta -\tilde{\Gamma} \vartheta_{\mathrm{a}}\partial_t\vartheta \right] \nonumber\\
&+i{\chi \over \beta} \left[D_\phi (\partial_i\vartheta_{\mathrm{a}})^2 +{D \over c_{\rm s}^2} (\partial_t\vartheta_{\mathrm{a}})^2 +\tilde{\Gamma} \vartheta_{\mathrm{a}}^2 \right]\,,
\end{align}
where the constants are those defined in \eqref{diff:DmG_def} and \eqref{eq:constants_sc}. The dispersion relation coming from \eqref{eq:L_pinned_superfluid2} is
\be
\omega^2 -\omega_{\rm p}^2 -c_{\rm s}^2 k^2 +i(\tilde{\Gamma} + D_\phi k^2)\omega +i {D \over c_{\rm s}^2}\omega^3 =0\,,
\ee
which has the same roots as \eqref{eq:superconductor_long_eom_dr} to first order in the dissipative coefficients, leading to the same pinned superfluid sound mode \eqref{eq:superfluid_long_pd_sqrt}. From the point of view of the (superfluid) medium, the dynamical gauge sector gives rise to all possible symmetry-breaking terms, which leads to the relaxation and pinning of the superfluid.


\subsubsection{Recovering the standard formulation of superconductivity in matter}\label{sec:pinned_superfluid_eoms}


Finally, let us see how we can recover the more conventional description of a superconductor in a thermal medium, along the lines of sec.~\ref{sec:EM_matter_conv}. For convenience, we reinstate the field $\phi$ from \eqref{eq:action_superfluid_B} since it now acquires a precise physical meaning: it is the Goldstone mode associated with the spontaneously broken $U(1)$ gauge symmetry. Maxwell's equations take the same schematic form as in \eqref{eq:Maxwell_matter_conv}, but because the medium is superconducting now, the currents on the right-hand side also contain a supercurrent component, built from the Goldstone field $\phi$; see \cite{tinkham2004introduction,svistunov2015superfluid} for further details.

We begin by defining the chemical potential and superfluid velocity
\begin{equation}\label{eq:Josephson1}
    \mu \equiv B_{0}\,,\quad \xi_{i}\equiv B_{i} \qquad\Rightarrow\quad \partial_t \xi_{i} = -E_i +\partial_i\mu \,.
\end{equation}
Note that in the present setup the first equation is the Josephson relation between the chemical potential $\mu$ and the phase $\phi$, which reflects the fact that the latter  is the variable canonically conjugate to the charge density $n$, $[n,\phi]=-i$. Here, the Josephson relation appears as a definition of the chemical potential in a specific hydrodynamic frame \cite{Delacretaz:2021qqu}.\footnote{However, there also exist formulations in which the Josephson relation \eqref{eq:Josephson1} is derived as an equation of motion from an enhanced action \cite{Akyuz:2023lsm,Huang:2024rml,Firat:2025upx}.} In the superfluid hydrodynamic case, with a spontaneously broken global $U(1)$ symmetry, the gauge fields on the right-hand side of the definitions \eqref{eq:Josephson1} are external sources; here they are dynamical fields.

Using the expansions in \eqref{eq:guvw_superconductor_exp}
and ignoring the noise terms, the superconductor Lagrangian \eqref{eq:action_superconductor} can be written as 
\begin{equation}\label{eq:action_superfluid_mu_2}
    \mathcal{L}=\tilde{\chi}B_{{\rm a}0} \mu + \tilde{f}_{\rm s} B_{{\rm a}i} \xi_{i} +\tilde{\epsilon} \left[  -B_{{\rm a}0} \partial_i E_i + B_{{\rm a}i} \partial_t E_i \right] - \frac{\kappa_{\rm B}}{2} F_{{\rm a}ij}F_{ij}\,.
\end{equation}
The equations of motion \eqref{eq:eoms_superfluid} are now expressed as
\begin{subequations}\label{eq:eoms_superfluid_muj_2}
    \begin{align}
        \tilde{\epsilon}\partial_i E_i&=J^0\,,\\
        -\kappa_{\rm B} \partial_j F_{ij} +\tilde{\epsilon} \partial_t E_i &=-J_i \label{eq:eoms_superfluid_muj_2b}\,,
    \end{align}
\end{subequations}
where we now identify the conserved medium current
\begin{equation}
    J^0= \tilde{\chi} \mu \,, \qquad\qquad J^i= \tilde{f}_{\rm s} \xi^i \,.
\end{equation}
In superfluid hydrodynamics the gauge field in this current is a contact term; however, now it encodes the coupling to the photon sector. We can isolate the contribution from the phase field $\phi$ by defining the modified current
\begin{equation}
    \hat{J}^0= \tilde{\chi} \partial_t\phi =J^0-\tilde{\chi} A_0 \,, \qquad\qquad \hat{J}^i= \tilde{f}_{\rm s} \partial^i \phi =J^i -\tilde{f}_{\rm s} A^i\,.
\end{equation}
As explained in sec.~\ref{sec:pinned superfluid}, we expect this current to be non-conserved, and to obey the equations of pinned and relaxed superfluid hydrodynamics. We can see how this appears here by noting that its divergence is
\begin{align}
    \partial_t \hat{J}^0 +\partial_i \hat{J}^i = -\tilde{\chi} \partial_t A_0 -\tilde{f}_{\rm s} \partial_iA^i\,,
\end{align}
which in the Coulomb gauge $\partial_i A^i=0$ becomes
\be
    \partial_t \hat{J}^0 +\partial_i \hat{J}^i = -\tilde{\chi} \partial_t A_0\,.
\ee
Now, the longitudinal part of \eqref{eq:eoms_superfluid_muj_2b} implies that
\be
\tilde{\epsilon} \partial_t \partial_i A_0 = -\tilde{f}_{\rm s} \partial_i \phi \qquad \Longrightarrow \qquad \tilde{\epsilon} \partial_t A_0 = -\tilde{f}_{\rm s} \phi \,.
\ee
Combining the above we arrive at 
\be
   \partial_t \hat{J}^0 +\partial_i \hat{J}^i = {\tilde{\chi} \tilde{f}_{\rm s} \over \tilde{\epsilon}} \phi\,,
\ee
which has the same form the current non-conservation equation of \cite{Delacretaz:2021qqu}. Indeed, we can make a precise identification by redefining
\be
\mathcal{J}^\mu = {\chi f_{\rm s} \over \tilde{\chi} \tilde{f}_{\rm s}} \sqrt{r_k} \hat{J}^\mu\,, \qquad \mathcal{\theta} = \sqrt{r_k} \phi\,,
\ee
leading to the current constitutive relations 
\begin{align}
    \mathcal{J}^0 &= -\chi \partial_t\mathcal{\theta} +\frac{\chi D}{c_{\rm s}^2}\partial_t^2\mathcal{\theta}+ \dots\,,\\
    \mathcal{J}^i &= f_{\rm s} \partial^i\mathcal{\theta} +\chi D_\phi \,\partial^i\partial_t\mathcal{\theta}+ \dots\,,
\end{align}
and the non-conservation equation of a pinned superfluid,
\begin{equation}
    \partial_t\mathcal{J}^0 + \partial_i\mathcal{J}^i= \chi \omega_{\rm p}^2\mathcal{\theta} +  \chi \tilde{\Gamma}\partial_t\mathcal{\theta} + \dots\,.
\end{equation}

Finally, let us consider the decoupling limit of the above system. As explained in sec.~\ref{sec:EM_matter_conv}, in this limit the medium degrees of freedom decouple from the $U(1)$ gauge field, so we expect that the longitudinal sector will simply describe the usual $U(1)$ probe superfluid.  Indeed, in the limit \eqref{eq:dec_limit} the transverse photons become gapless again as in \eqref{eq:trans_gapless_dec}, and the longitudinal sector reduces to the superfluid hydrodynamic action, leading to the usual sound mode
\be
\omega = \pm c_{\rm s}\, k -{i \over 2}(D+D_\phi)\, k^2+\dots \,.
\ee
This can also be seen by taking the decoupling limit of \eqref{eq:superfluid_long_pd_sqrt} directly.

\section{Dissipative gravity in a thermal medium} \label{sec:gravity}

Our final topic is dissipative scalar systems in the presence of dynamical gravity. As a minimal case, we take the medium to be a fluid, as any other medium described by the same degrees of freedom has a smaller internal symmetry group, so its EFT necessarily contains the fluid terms. We first review the Schwinger--Keldysh construction for a dissipative fluid coupled to an external metric in sec.~\ref{subsec:gravity}, following the lecture notes~\cite{Liu:2018kfw}. The metric is made dynamical by adding the Einstein tensor contracted with the advanced metric (in the semi-classical limit) and integrating over it. 

\subsection{Gravity in the Schwinger--Keldysh formalism} \label{subsec:gravity}


To construct sums and differences of tensors that live on the two copies of physical spacetime, they have to be pulled back to a common reference spacetime with coordinates $\sigma^A$. This requires the maps $X^\mu_{1,2}(\sigma)$, four on each copy, in terms of which the metrics and scalars on the two contours become
\begin{align}
h_{1,2AB}(\sigma) & \equiv {\partial X^\mu_{1,2} \over \partial \sigma^A}{\partial X^\nu_{1,2} \over \partial \sigma^B}\, g_{1,2\mu \nu}[X_{1,2}(\sigma)] \, , \\
\Phi_{1,2}(\sigma) &\equiv \phi_{1,2}[X_{1,2}(\sigma)] \, ,
\end{align}
respectively. The maps play the role of the compensators of sec.~\ref{sec:ohmic}, but in gravity they are needed even to define dissipation, as we show explicitly in sec.~\ref{subsec:minimum}. In the semi-classical limit (or to leading order in advanced fields)
\be
X^\mu_{1,2}(\sigma) = X^\mu(\sigma) \pm {1\over 2} X^\mu_{\rm a}(\sigma) \, ,
\ee
the physical and advanced fields on the reference spacetime are
\begin{align}
\Phi(\sigma) &= \phi[X(\sigma)] \, , \\ \label{eq:Phia_gravity}
\Phi_{\rm a}(\sigma) &= \phia[X(\sigma)] + X^\mu_{\rm a}\, \partial_\mu \phi[X(\sigma)] \, ,
\end{align}
where $\phi$ and $\phia$ are built from the two copies at the same point.\footnote{Regarding the last relation, we observe that the advanced field on the reference spacetime does not equal the advanced field calculated from the two copies (and evaluated at the same point), but receives an extra contribution from expanding the two maps. Explicitly, this is
\begin{equation*}
\Phi_{\rm a}(\sigma) =\phi_1[X(\sigma)] -  \phi_2[X(\sigma)] + {1\over 2}X_{\rm a}^\mu \partial_{\mu} \left( \phi_1[X(\sigma)] + \phi_2[X(\sigma)] \right) + \mathcal{O}\left(X_{\rm a}^2\right) = \phi_{\rm a} [X(\sigma)] + X^\mu_{\rm a}\partial_{\mu} \phi [X(\sigma)] \, .
\end{equation*}
}
The same holds for the metric or any other tensor of the theory
\begin{align}
h_{AB}(\sigma) &= {\partial X^\mu \over \partial \sigma^A} {\partial X^\nu \over \partial \sigma^B}\, g_{\mu \nu }[X(\sigma)] \, , \\ \label{eq:advanced_metric_invariant}
h_{{\rm a}AB}(\sigma) &= {\partial X^\mu \over \partial \sigma^A} {\partial X^\nu \over \partial \sigma^B}\, C_{{\rm a}\mu \nu}[X(\sigma)] \, ,
\end{align}
with $X^\mu_{\rm a}$ regarded as a vector in physical spacetime and $C_{\rm a \mu \nu} $ given in \eqref{eq:invariant_metric_combination}.\footnote{We should emphasize the following point: in the semi-classical expansion, the advanced metric is a variation field, i.e.~it behaves as $g_{\rm a \mu \nu} \sim \delta g_{\mu \nu}$, and its indices are raised and lowered with the physical metric. A variation with respect to the inverse metric would instead give $\delta g^{\mu \nu} = - g^{\alpha \mu} g^{\beta \nu} \delta g_{\alpha \beta}$, which is minus the advanced metric with its indices raised. To avoid possible confusion later on, in this work we \textit{define} the advanced metric as the variation of the metric with lower indices, and $g^{\mu \nu}_{\rm a}$ denotes this object with both indices raised by the physical metric.} In this section $X^\mu$ denotes the full map, which is the identity in the rest frame of the fluid, whereas in sec.~\ref{subsec:brownian_graviton} the same symbol denotes its deviation from the identity. Under advanced diffeomorphisms
\be \label{eq:advanced_diffs}
g_{{\rm a}\mu\nu} \to g_{{\rm a}\mu\nu} - \mathcal{L}_{\xia} g_{\mu\nu} \, , \qquad \phia \to \phia - \xi^\mu_{\rm a}\, \partial_\mu \phi \, , \qquad X^\mu_{\rm a} \to X^\mu_{\rm a} + \xi^\mu_{\rm a} \, ,
\ee
$C_{{\rm a}\mu\nu}$ and $\Phi_{\rm a}$ remain invariant.

The reference spacetime is identified with the rest frame of the medium,
where the local thermal vector is aligned with the flow of time, $\mLbl\sigma^0 = \beta $ and $\beta_{\ell}^A= \beta \delta^A_0$. The dynamical KMS transformation acts on scalars as
\be \label{eq:kms_phi}
\delta_{\rm KMS} \Phi_{\rm a}(\sigma) = i\beta  \,  {\partial \over \partial \sigma^0} \Phi(\sigma) \, ,
\ee
and in a generic coordinate system using \eqref{eq:Phia_gravity} and $\beta\, \partial_{\sigma^0} =
\beta^\mu_\ell \partial_\mu$, this can be written as
\be
\delta_{\rm KMS} \phi_{\rm a}(X)  + \partial_\mu \phi(X)  \, \delta_{\rm KMS} X^\mu_{\rm a}   = i \beta \, \delta^\mu_0 \partial_\mu \phi(X) +i (\beta_{\ell}^\mu -\beta \, \delta^\mu_0) \partial_\mu \phi(X)  \, ,
\ee
which suggests the following split \cite{Glorioso:2017fpd}
\begin{align} \label{eq:fluid_scalar}
\phia &\rightarrow \phia(X) + i\beta \,\partial_t \phi(X) \, , \\
X^\mu_{\rm a} &\rightarrow X^\mu_{\rm a} + i (\beta_{\ell}^\mu - \beta \delta^\mu_0) \, .
\end{align}
We now proceed to construct the SK action for a dissipative fluid in the presence of dynamical gravity. 

We start from the action of a neutral fluid which has the following symmetries: it is invariant under relabelings of the fluid elements
\be \label{eq:spatial_diffeos_fluid}
\sigma^i \rightarrow \tilde{\sigma}^i(\sigma^j) \, ,
\ee
and the ``clock shift''
\be \label{eq:chemical_time_shift}
\sigma^0 \rightarrow \sigma^0 + f(\sigma^i) \, .
\ee
This symmetry implies that we are free to perform time reparameterizations at each fluid element independently, and mirrors the fact that, in the normal phase of a charged fluid, we are free to perform independent $U(1)$ phase rotations at each fluid element. The invariants built from the maps are the fluid velocity 
\be \label{eq:fluid_velocity}
u^\mu = {1\over \sqrt{-h_{00}}}{\partial X^\mu \over \partial \sigma^0} \, ,
\ee
the projector ($\Delta^{\mu\nu}$) built from $u^\mu$ and the local thermal vector $\beta_{\ell}^\mu=\beta_{\ell} u^\mu$. In the generalized Landau frame and to first order in derivatives and second order in advanced fields, the action is \eqref{eq:master} with $Q = g_{\mu\nu}$, $\Qa = C_{{\rm a}\mu\nu}$, $\beta^\mu \rightarrow \beta^\mu_{\ell}$ and $\mN =
2N^{\mu\nu\kappa\lambda}$,
\be \label{eq:action_hydro}
S_{\rm fluid} = \int \ud^d x\,\sqrt{-g}\, \left[ C_{\rm a \mu\nu} \left( \mathcal{E}^{\mu\nu}_{\rm (nd)} - N^{\mu\nu \kappa\lambda}\, \mathcal{L}_{\beta_\ell} g_{\kappa\lambda} \right) + i N^{\mu\nu\kappa\lambda} \, C_{\rm a \mu\nu} C_{\rm a \kappa \lambda}\right] \, ,
\ee
where $\mathcal{E}^{\mu\nu}_{\rm (nd)}$ stands for the non-dissipative part of the metric eom,
\be \label{eq:End_fluid}
\mathcal{E}^{\mu\nu}_{\rm (nd)} = {1\over 2}\left( T^{\mu\nu}_{\rm (nd)} - {1\over\kappa^2}\, G^{\mu\nu} \right) , \qquad T^{\mu\nu}_{\rm (nd)} = \epsilon_0(\beta_{\ell})\,u^\mu u^\nu + p_0(\beta_{\ell})\,\Delta^{\mu\nu} \, ,
\ee
and the noise kernel is transverse to $u^\mu$,
\be \label{eq:noise_kernel_fluid}
4\beta_{\ell} N^{\mu\nu\kappa\lambda} = 2\eta \left( \Delta^{\kappa (\mu} \Delta^{\nu) \lambda } - {1\over d-1}\,  \Delta^{\mu \nu} \Delta^{\kappa \lambda} \right) + \zeta\, \Delta^{\mu \nu} \Delta^{\kappa \lambda} \, ,
\ee
with $\eta$ and $\zeta$ the shear and bulk viscosities. The drift term gives the first-order viscous stress tensor in the Landau frame. 

Since gravity is dynamical, we can choose to work in two types of gauges: the first one fixes the metric and leaves the Stueckelberg fields explicitly in the action. Examples include the synchronous gauge of sec.~\ref{subsec:brownian_graviton} or the flat gauge used in the standard EFT of inflation. The second option is to fix the Stueckelberg fields by moving to the rest frame of the fluid by setting $X^\mu(\sigma)=\sigma^\mu$ and $X^\mu_{\rm a}=0$, which is analogous to setting $\phi=\phia=0$ in sec.~\ref{sec:EM_medium}, and then the fluid degrees of freedom are carried by the metric. In either case, we find that the action describes the sound and the transverse diffusive modes of the fluid together with the two tensor modes. It is the gravitational counterpart of \eqref{eq:action_diff_B}, with \eqref{eq:chemical_time_shift} in place of \eqref{eq:diff_chemical_shifts}, and the counterpart of \eqref{eq:action_superfluid_B} is constructed at the end of sec.~\ref{subsec:warm}.
\subsection{The minimum number of the medium's degrees of freedom} \label{subsec:minimum}

In the electromagnetic examples of secs.~\ref{subsec:ohmlaw} and \ref{sec:EM_medium} the compensator, 
which is a degree of freedom describing the charge carried by the medium, is not a necessary ingredient for every local dissipative electromagnetic theory. For example, the theory of photons in an insulator \cite{Yoshimura:2026vil} is local and built from the photon alone, because there exists an object that is invariant under both gauge symmetries, the field strength. In gravity there is no such object, because any advanced tensor shifts under \eqref{eq:advanced_diffs} by minus the Lie derivative of its retarded partner.\footnote{Similarly, there are no advanced tensors invariant under deformed diffeomorphisms \cite{Christodoulidis:2025vxz,Christodoulidis:2025ymc,Lausdei:2026iwe}. Because these are formulated as symmetries of the drift term, the previous obstruction means they cannot be generalized to the noise sector. However, even if that were possible, a drift term invariant under deformed diffeomorphisms violates the Onsager relations, in complete analogy to the case of deformed gauge symmetries (see the discussion around eq.~\eqref{eq:identity_deformed}). At this point, note also that ref.~\cite{Kaplanek:2025moq} first showed that the equations of motion of the open model of \cite{Salcedo:2024nex} can be obtained  from the Maxwell action multiplied by a time-dependent factor. We find that the same holds for deformed diffeomorphisms: the drift terms of refs.~\cite{Christodoulidis:2025vxz,Christodoulidis:2025ymc} follow from the closed action with $L_{\rm ADM}/\kappa^2(t)$, with $L_{\rm ADM}$ the Lagrangian of the ADM decomposition without the total derivative term, and that of ref.~\cite{Lausdei:2026iwe} from $\sqrt{-g}\,R/\kappa^2(t)$.} The question is then how many of the maps $X^\mu$ are required.
 
As we have explained in secs.~\ref{subsec:brownian_graviton} and \ref{subsec:gravity} the local thermal vector $\beta_{\ell}^\mu$ has to be built from dynamical fields, otherwise it breaks diffeomorphism invariance explicitly. The minimal possibility is a single scalar, the inverse time map $\sigma^0(x)$, with $\beta_{\ell}^\mu$ proportional to the vector normal to its level hypersurfaces. Let us assume that that the low-energy degrees of freedom are only the metric and $\sigma^0$; diffeomorphism invariance requires $\sigma^0$ to enter through combinations such as
\be
h^{00}(\sigma) = {\partial \sigma^0 \over \partial X^\mu} {\partial \sigma^0 \over \partial X^\nu}\, g^{\mu \nu}[X(\sigma)] \, ,
\ee
or e.g.~through $h^{0\nu} \equiv g^{\mu\nu}\, \partial \sigma^0/\partial X^\mu$, which is a vector in physical spacetime (the foliation decomposition of App.~\ref{app:thread_vs_foliation}). By assumption there are no other fields and the spatial maps become trivial,
\be \label{eq:xi_maps}
X^i (\sigma)= \sigma^i \, ,
\ee
so that $X^\mu_{\rm a} = (X^0_{\rm a},0)$, and the action must be invariant under advanced spatial diffeomorphisms $\xi^i_{\rm a}(x)$ without compensating fields in the spatial directions. 
Every component of $C^{\mu\nu}_{\rm a}$ except $C^{00}_{\rm a}$ shifts by terms containing derivatives of $\xi^i_{\rm a}$, which are arbitrary, so $C^{00}_{\rm a}$ becomes the only candidate building block of the noise without derivatives, and even this is not invariant under advanced diffeomorphisms since it transforms as
\be \label{eq:C00_variation}
\delta C^{00}_{\rm a} = \xi^i_{\rm a}\, \partial_i g^{00} \, .
\ee
The gradient $\partial_i g^{00}$ is proportional to the acceleration of the observers normal to the hypersurfaces of constant $\sigma^0$ and does not vanish in general. Hence, even in this case all four maps must appear as degrees of freedom, and in the presence of dynamical gravity a medium cannot absorb only energy from a system, but it has to absorb momentum as well. Note that the same conclusion holds for any number of medium dof smaller than four (in general, smaller than the number of spacetime dimensions). Therefore, a local SK action with dynamical gravity either has no residual physical or advanced diffeomorphism symmetry in the gauge where the medium degrees of freedom are set to zero (the unitary gauge) or has to contain the medium degrees of freedom explicitly to make diffeomorphism invariance manifest.

\subsection{Multi-clock gravitational EFT
} \label{subsec:warm}


We continue by adding a scalar field to the gravity--fluid system of sec.~\ref{subsec:gravity}. An SK EFT of this system was first written in ref.~\cite{Lau:2024mqm}, with the friction coefficient $\Gamma$ and the viscosities $\eta$ and $\zeta$ as the only dissipative coefficients, taken as functions of the temperature; a coupling of the scalar to the expansion of the fluid was noted there as allowed but not included. Here, to second order in advanced fields and first order in derivatives of the fluid and the metric, we include spatial derivatives of the scalar field and cross-couplings between the scalar and the metric in both the drift and the noise, whose coefficients are constrained by positivity of the noise.

The scalar field and the fluid provide the two complementary decompositions of app.~\ref{app:thread_vs_foliation}: the foliation by the constant-$\phi$ hypersurfaces and the threading by the fluid worldlines. We can use either of them to fix time diffeomorphisms (the fluid up to space-dependent shifts \eqref{eq:chemical_time_shift}) and for this reason we refer to this system as \textit{multi-clock}. One could work in the unitary gauge of the scalar field defined by $\delta \phi = 0$, as in the EFT of inflation \cite{Cheung:2007st}, but then the invariant metric combination should be constructed using the scalar field instead of the fluid maps, and the latter would have to appear outside the invariant combination \eqref{eq:invariant_metric_combination}, significantly complicating the action. We avoid this by just adding the scalar field as a new field and forming its advanced invariant combination using the fluid maps.

The scalar introduces a second vector in the theory, its gradient, which decomposes along and orthogonal to the local thermal vector as
\be
\partial^\mu \phi = - (u^\alpha \partial_\alpha \phi)\, u^\mu + D^\mu \phi \, , \qquad D^\mu \equiv \Delta^{\mu\alpha} \nabla_\alpha \, ,
\ee
where $\nabla_\alpha$ is the covariant derivative of the full spacetime. We count $\partial_\mu \phi$, and hence both $u^\alpha \partial_\alpha \phi$ and $D^\mu \phi$, as zeroth order in derivatives, as in the EFT of inflation, while derivatives of the fluid variables and of the metric are first order. 
Our collective fields are $Q = (\phi, g_{\mu\nu})$ and $\Qa = (\Phi_{\rm a}, C_{{\rm a}\mu\nu})$, with $\Phi_{\rm a}$ denoting the invariant scalar combination given in \eqref{eq:Phia_gravity}, and the noise kernel is
\be \label{eq:noise_matrix}
\mN = \begin{pmatrix}
    \mN_{\phi} & \mN_{\phi{\rm g}} \\
    \mN_{{\rm g}\phi} & \mN_{\rm gg}
\end{pmatrix}
\equiv
\begin{pmatrix}
    2\, \Gamma / \beta_{\ell} & N^{\mu \nu} \\
    N^{\mu\nu} & 2 N^{\mu \nu \kappa \lambda}
\end{pmatrix} \, .
\ee
To second order in advanced fields and to zeroth order in derivatives acting on advanced fields in the noise sector, the master action \eqref{eq:master} gives
\be  \label{eq:action_full}
S_{\rm EFT} = \int \ud^d x \sqrt{-g} \left[ C_{{\rm a}\mu\nu}\, \mE^{\mu \nu} + \Phi_{\rm a}\, \mE_\phi + i N^{\mu \nu \kappa \lambda}\, C_{{\rm a}\mu\nu} C_{{\rm a}\kappa \lambda} + i\, {\Gamma \over \beta_{\ell}}\, \Phi_{\rm a}^2 +i\, \Phi_{\rm a} N^{\mu \nu}\, C_{{\rm a}\mu \nu} \right] \, ,
\ee
with the deterministic eom
\begin{align}
\mE_{\phi} & = \End_{\phi} - \Gamma\, u^\mu \partial_\mu \phi - {1\over 2}\, N^{\mu\nu}\, \mLbl g_{\mu\nu}  \, , \label{eq:Ephi} \\
\mE^{\mu \nu} & = \mathcal{E}^{\mu \nu}_{\rm (nd)} - N^{\mu \nu \kappa \lambda}\, \mLbl g_{\kappa \lambda} - {1\over 2}\, N^{\mu \nu}\, \mLbl \phi \, , \label{eq:Emunu}
\end{align}
where $\mathcal{E}^{\mu\nu}_{\rm (nd)}$ is the non-dissipative part \eqref{eq:End_fluid} with $T^{\mu\nu}_{(\phi)}/2$ added, $T^{\mu\nu}_{(\phi)}$ is the stress-energy tensor of the scalar field and $\End_\phi=0$ is the scalar field equation of the closed theory.

As for the fluid alone, in the generalized Landau frame $\mN_{\rm gg}$ is transverse to $u^\mu$ and since $\mN$ is positive semi-definite, no components along $u^\mu$ are allowed in $\mN_{{\rm g}\phi}$, so the cross kernel is transverse as well. To this order
\be \label{eq:cross_kernel}
\beta_{\ell} N^{\mu\nu} = n_1 \Delta^{\mu \nu} + n_2\, D^\mu  \phi \, D^\nu \phi \, ,
\ee
and $\mN_{\rm gg}$ acquires, in addition to \eqref{eq:noise_kernel_fluid}, terms involving $D^\mu \phi$,
\be
\begin{aligned} \label{eq:noise_kernel_graviton}
4 \beta_{\ell} N^{\mu \nu \kappa \lambda} =\, & \, 2 \eta \left( \Delta^{\kappa (\mu} \Delta^{\nu) \lambda } - {1\over d-1}\,  \Delta^{\mu \nu} \Delta^{\kappa \lambda} \right)  + \zeta\, \Delta^{\mu \nu} \Delta^{\kappa \lambda} + w_3\,  D^\mu \phi \,D^\nu \phi \,  D^\kappa \phi \,D^\lambda \phi \\
& + w_4 \left(\Delta^{\mu \nu} D^\kappa \phi \,D^\lambda \phi  + \Delta^{\kappa \lambda} D^\mu \phi \,D^\nu \phi \right) + 4 w_5\, D^{(\mu} \phi \, \Delta^{\nu) (\kappa} D^{\lambda)}\phi \, .
\end{aligned}
\ee
The coefficients in \eqref{eq:noise_matrix}--\eqref{eq:noise_kernel_graviton} are in principle functions of the field and the inverse temperature, constrained by positivity of $\mN$.

The non-dissipative parts of \eqref{eq:Ephi} and \eqref{eq:Emunu} are related via the Noether identity
\be \label{eq:noether_full}
2\nabla_\mu \mathcal{E}^{\mu \nu}_{\rm (nd)} = \partial^\nu \phi \, \End_{\phi} + \nabla_\mu T^{\mu\nu}_{\rm (nd)}  \, ,
\ee
which follows from diffeomorphism invariance of the non-dissipative part (i.e.~the closed actions for the scalar field and Einstein--Hilbert term). With \eqref{eq:noether_full} and the local first law $\epsilon_0 + p_0 = -\beta_{\ell}\, \partial_{\beta_{\ell}} p_0$, under the dynamical KMS transformation the extra term \eqref{eq:kmscheck} is again a total derivative,
\be
\mLbl g_{\mu\nu}\,\mathcal{E}^{\mu\nu}_{\rm (nd)} + \mLbl \phi\, \End_{\phi} = \nabla_\mu \left[ p_0\, \beta_{\ell}^\mu + \left( T_{(\phi)}^{\mu\nu} - {1\over \kappa^2}\, G^{\mu\nu} \right) {\beta_{\ell}}_\nu \right] \, .
\ee
Lastly, since the dissipative part involves the Lie derivative of the metric along the local thermal vector, dissipative terms built from the extrinsic curvature related to the constant-$\phi$ hypersurfaces, such as $K^{(n)}_{\mu \nu} \equiv (\delta^\kappa_\mu + n^\kappa n_\mu)\nabla_\kappa n_\nu$ with $n_\mu$ their unit normal, are excluded at linear order by the dynamical KMS symmetry, as they do not involve the local thermal vector. These terms can, of course, appear in the non-dissipative part in specific combinations that preserve diffeomorphism invariance of the closed part (see e.g.~\cite{Cheung:2007st}).

An example of a multi-clock EFT is warm inflation \cite{Berera:1995ie,Berera:2023liv} which assumes that the inflaton and other gravitational dof are coupled to a fluid in local thermal equilibrium. On a spatially flat Friedmann--Lema\^{i}tre--Robertson--Walker (FLRW) background, homogeneity and isotropy force the fluid velocity to be $u^\mu=\delta^\mu_0$, and for a radiation fluid with $p_0 = \epsilon_0/3$ and a canonical scalar field with potential $V$, varying the action \eqref{eq:action_full} yields, with $H$ the Hubble rate, \eqref{eq:action_full} yields the Friedmann constraint, the inflaton evolution equation, and the continuity equation of the fluid
\begin{align}
&3\kappa^{-2} H^2 = {1 \over 2}\, (\partial_t\phi)^2 + V + \epsilon_0 \, , \label{eq:friedmann} \\
&\partial_t^2\phi + (3H + \Gamma)\, \partial_t\phi + V_{,\phi} + 3 n_1 H = 0 \, , \label{eq:kg} \\
&\partial_t\epsilon_{0} + 4 H \epsilon_{0} = \Gamma (\partial_t\phi)^2 + 6 n_1 H \partial_t\phi + 9 \zeta H^2 \, . \label{eq:continuity}
\end{align}
For this model, positivity of the noise kernel requires
\be \label{eq:positivity}
\Gamma \geq 0 \, , \qquad \zeta \geq 0 \, , \qquad \Gamma \zeta \geq n_1^2 \, .
\ee
The standard warm inflation scenario corresponds to $ \zeta = 0$ in which case the above relations also force $n_1=0$. 

Let us finish this section by noting that an equivalent formulation of the theory with the clock field does not include the symmetry \eqref{eq:chemical_time_shift}, and the scalar field is then interpreted as the Goldstone mode of the spontaneously broken time translations. This means that we can remove the scalar field and the clock shift symmetry \eqref{eq:chemical_time_shift} 
which is the counterpart of passing from \eqref{eq:action_diff_B} to \eqref{eq:action_superfluid_B}. In physical spacetime, the inverse time map becomes a physical quantity
\be \label{eq:clock}
\sigma^0 \equiv \Pi(X) = X^0 + \pi(X) \, ,
\ee
where $\pi$ is the Goldstone of broken time translations, so that $X^0(\sigma) = \sigma^0 - \pi[X(\sigma)]$, and the velocity remains \eqref{eq:fluid_velocity}. Since $\Pi_{1,2}[X_{1,2}(\sigma)]=\sigma^0$ on both copies, the invariant advanced field \eqref{eq:Phia_gravity} of the clock vanishes identically,
\be \label{eq:clock_advanced}
\pi_{\rm a} + X^\mu_{\rm a}\, \partial_\mu \Pi = 0 \, ,
\ee
and this fact can be used to determine $X^0_{\rm a}$ in terms of $\pi_{\rm a}$ and $X^i_{\rm a}$. Note that $\Pi$ (or $\sigma^0$) does not become a building block of the theory, and instead has to appear differentiated in the action to preserve the KMS symmetry; \eqref{eq:chemical_time_shift} now becomes a constant shift. The action is therefore \eqref{eq:action_full} with the replacements 
\be
\phi \to \Pi \, ,\qquad \Phi_{\rm a}\rightarrow  0 \, ,
\ee
and the kernel of \eqref{eq:noise_matrix} reduces to $\mathcal{N}_{\rm gg}$ in both the drift and the noise, so that the last term of \eqref{eq:Emunu} is absent.

\section{Summary and future directions
}\label{sec:summary}

In this work we have examined local dissipative gauge theories and gravity in the Schwinger--Keldysh (SK) formalism. To construct such theories, we impose the dynamical KMS symmetry, write a local noise, derive the corresponding dissipative term, and ask when the resulting action is consistent.

In sec.~\ref{subsec:brownian} we examined the free Brownian particle, describing the open dynamics of the Goldstone of a non-conserved global $U(1)$ charge. In the SK action, non-conservation shows up as the absence of the advanced shift symmetry, while the retarded one remains. Assuming that the total charge of the system and environment is conserved, a dynamical compensator restores the advanced symmetry and the local Brownian action is recovered at infinite susceptibility (or mass) of the compensator at fixed friction. We then applied the same method in secs.~\ref{subsec:ohmlaw} and \ref{subsec:brownian_graviton} to electromagnetism and gravity, where the Brownian analogues are Ohm's law and damped gravitational waves, respectively. In both cases the local Brownian actions make sense only as gauge-fixed actions, in the temporal and the synchronous gauge, respectively. Undoing the gauge fixing, while remaining in the local description, requires dynamical degrees of freedom of the medium, and the resulting covariant completions are subsets of the actions of charge diffusion and of dissipative hydrodynamics coupled to the dynamical fields. The Brownian actions are then recovered in certain limits. 

In sec.~\ref{sec:electromagnetism} we made the gauge field dynamical in $U(1)$ diffusion and in the superfluid, obtaining electromagnetism in a thermal medium and a dissipative superconductor. Then we showed how integrating out the photon yields relaxed $U(1)$ diffusion and the pinned pseudo-superfluid in each phase respectively. It would be interesting to generalize this analysis beyond quadratic order in the fields, as well as to non-abelian gauge theories.

Finally, in sec.~\ref{sec:gravity} we studied dissipation in gravitational systems. Unlike e.g.~electromagnetism in an insulator, a local dissipative theory cannot be built without explicit degrees of freedom of a medium because of the absence of advanced tensors invariant under advanced diffeomorphisms (the analogue of a field strength in the abelian case). In physical terms, this means that a medium cannot absorb energy without also absorbing momentum. We then added a scalar field to the SK EFT to obtain a multi-clock system that may describe e.g.~warm inflation. A natural next step would be to consider other types of media, such as solids along the lines of \cite{Zaanen:2021zqs,Endlich:2012pz}. It would be interesting to extend the EFT to include gauge fields, e.g.~to describe magnetic fields that may play a role in the early universe.

\paragraph{Note added:} While this work was being finalized, ref.~\cite{Nishii:2026mlo} appeared, which also extends ref.~\cite{Lau:2024mqm} with applications to warm inflation. Its general action includes the coefficient $n_1$ of \eqref{eq:cross_kernel}, as a mixing of scalar friction and bulk viscosity, but not the terms with $n_2$, $w_3$, $w_4$ and $w_5$, which are of higher order if $D^\mu \phi$ is counted as first order in derivatives. After this work was completed we were also informed of the forthcoming work~\cite{pajer}, which also studies electromagnetism in a medium, and partially overlaps with sec.~\ref{sec:EM_medium}.

\acknowledgments
We would like to thank Toshifumi Noumi, Kanji Nishii, Enrico Pajer, Lennard Dufner, Thomas Colas, Santiago Ag\"u\'{\i} Salcedo, and the organisers and participants of the workshop ``Contours 2026--Effective Field Theories Meet the Schwinger--Keldysh Formalism'' for useful discussions.
PC was supported in part by the Basic Science Research Program through the National Research Foundation of Korea (RS-2024-00336507). VZ acknowledges support from UK Research and Innovation (UKRI) under the UK government’s Horizon Europe guarantee (EP/Y00468X/1).
The authors used ChatGPT (OpenAI, GPT-5.5 Pro and GPT-6 Astra) and Claude (Anthropic, Fable 5.1 and Opus 5.5) to aid in some technical derivations and improve the presentation of the text. All output was checked by the authors, who take full responsibility for the content. There is no underlying data associated to this research. For the purpose of open access, the authors have applied a Creative Commons Attribution (CC BY) licence to any Author Accepted Manuscript version arising from this submission.

\appendix

\section{The center of mass of a Caldeira--Leggett bath} \label{app:CL}

We start with the Caldeira--Leggett model of a Goldstone coupled to a bath of oscillators 
\be \label{eq:L-CL}
L=\frac12(\partial_t\phi)^2+\sum_i\left[\frac12 m_i(\partial_t x_i)^2-\frac12 m_i\omega_i^2\left(x_i-\lambda_i\phi\right)^2\right] \, ,\qquad \lambda_i\equiv\frac{c_i}{m_i\omega_i^2} \, ,
\ee
which is invariant under $x_i \to x_i + \lambda_i c$ and $\phi \to \phi + c$.  Without loss of generality we can set $\lambda_i=1$,\footnote{Equivalently we can rescale the bath fields and their masses, $\tilde x_i\equiv x_i/\lambda_i$ and $\tilde m_i\equiv\lambda_i^2m_i=c_i^2/(m_i\omega_i^4)$.} and obtain the Schwinger--Keldysh Lagrangian
\be \label{eq:LSK-resc}
L_{\rm SK}=\partial_t\phi\,\partial_t\phi_{\rm a}+\sum_i m_i\left[\partial_t x_i\,\partial_t x_{i{\rm a}}-\omega_i^2\left( x_i-\phi\right)\left(  x_{i{\rm a}}-\phi_{\rm a}\right)\right] \, ,
\ee
which is invariant under a shift of $x_i$ and $\phi$ by the same constant (and similarly for their advanced partners). As a next step, we define the center of mass and the relative coordinates 
\begin{align} \label{eq:psi-def}
\psi &\equiv\frac{1}{\chi_\psi}\sum_i  m_i x_i \, ,\qquad \chi_\psi\equiv\sum_i m_i \, , \\
 y_i &\equiv x_i-\psi \, ,
\end{align} 
where the relative fields are subject to the constraint $\sum_i  m_iy_i=0$. The cross terms of the kinetic energy vanish by the constraint, and $x_i - \phi = y_i - \Phi$, so the Lagrangian takes the form
\be \label{eq:LSK-CM}
\begin{aligned}
L_{\rm SK}=~&\partial_t\phi\,\partial_t\phi_{\rm a}+\chi_\psi\,\partial_t\psi\,\partial_t\psi_{\rm a}+\sum_i m_i\left[\partial_t y_i\,\partial_t y_{i{\rm a}}-\omega_i^2\left(y_i-\Phi\right)\left(y_{i{\rm a}}-\Phi_{\rm a}\right)\right]  \\
&+ \nu_{\rm a} \sum_i  m_i y_i + \nu \sum_i m_i  y_{i \rm a}  \, ,
\end{aligned}
\ee
where the Lagrange multipliers $\nu,\nu_{\rm a}$ enforce the constraints on the relative fields. For a factorisable initial density matrix, because the relative fields are coupled only to the invariant combination $\Phi$, after integrating them out, the action takes the form 
\be \label{eq:S-CM}
\begin{aligned}
S= \int\frac{\ud\omega}{2\pi}\Big[ & \omega^2 \phi_{\rm a}(-\omega)\phi(\omega) +  \omega^2 \chi_\psi\,\psi_{\rm a}(-\omega)\psi(\omega) +\Phi_{\rm a}(-\omega)\,D(\omega)\,\Phi(\omega)\\
&+\frac{i}{2}\,\mN(\omega)\,\Phi_{\rm a}(-\omega)\,\Phi_{\rm a}(\omega)\Big] \, .
\end{aligned}
\ee
Assuming a thermal state for the bath, the dynamical KMS symmetry fixes the noise kernel to $\mN=\coth(\beta\omega/2)\,\mathrm{Im}\,D$. Our goal is to explicitly calculate the drift term.

Varying \eqref{eq:LSK-CM} with respect to the advanced fields $y_{i{\rm a}}$ and $\nu_{\rm a}$ yields
\be \label{eq:y-eq}
\left(\omega_i^2-\omega^2\right)y_i=\omega_i^2\,\Phi+\nu \, ,\qquad \sum_i m_iy_i=0  \, .
\ee
Defining the collective propagator by summing the propagators for $y_i$ multiplied by their mass
\be \label{eq:G}
\mathcal{G}(\omega)\equiv\sum_i\frac{ m_i} {\omega_i^2-(\omega+i\epsilon)^2} \, ,
\ee
we can express $\nu$ in terms of $\Phi$
\be
\Phi\,(\chi_\psi+\omega^2\mathcal{G})+\nu\,\mathcal{G}=0 \, ,
\ee
hence, the drift term is
\be \label{eq:D}
D(\omega)=-\chi_\psi\left(\omega^2+\frac{\chi_\psi}{\mathcal{G}(\omega)}\right) \, .
\ee

Next, we take the continuum limit by assuming that the bath frequencies become a continuous variable spanning $[0,\Lambda]$, where $\Lambda$ is the UV cutoff of our theory, and replace every sum by an integral; here for simplicity we consider the $\Lambda\rightarrow \infty$ limit. Convergence of the susceptibility (or the total mass of bath oscillators in the rescaled description) implies that the mass density should be an integrable function
\be
\chi_{\psi} \equiv \sum_n m_n = \sum_n \rho(\omega_n)\delta \omega \rightarrow \int_0^\infty \ud \omega\, \rho(\omega) \, , \, ,
\ee
for $\omega_n=n\,\delta\omega$, and the limit $\delta\omega\to0$ should be taken before $\epsilon \to 0$. Similarly, the sums become integrals over $\rho$,
\be \label{eq:G-rho}
\mathcal{G}(\omega)=\int_0^\infty\ud\Omega\,\frac{\rho(\Omega)}{\Omega^2-(\omega+i \epsilon)^2} \, ,\qquad \mathrm{Im}\,\mathcal{G}(\omega)=\frac{\pi\rho(\omega)}{2\omega} \, .
\ee
Specifying the mass density as
\be \label{eq:Drude}
\rho(\Omega)=\frac{2\gamma}{\pi}\,\frac{1}{\Omega^2+\tau^{-2}} \, ,
\ee
the susceptibility becomes $\chi_\psi=\gamma\tau$, and using $\int_0^\infty\ud\Omega\,[\Omega^2-(\omega+i\epsilon)^2]^{-1}=i\pi/(2\omega)$ gives
\be \label{eq:G-Drude}
\mathcal{G}(\omega)=\frac{2\gamma}{\pi}\,\frac{1}{\omega^2+\tau^{-2}}\int_0^\infty\ud\Omega\left[\frac{1}{\Omega^2-(\omega+i\epsilon)^2}-\frac{1}{\Omega^2+\tau^{-2}}\right]=-\frac{\gamma\tau^2}{\omega(\omega\tau+i)} \, .
\ee
Then $\chi_\psi/\mathcal{G} + \omega^2 = -i\omega/\tau$, and we find
\be \label{eq:D-Drude}
D(\omega)=i\gamma\omega \, ,\qquad \mN(\omega)=\gamma\omega\coth\frac{\beta\omega}{2} \approx {2 \gamma \over \beta} ~\text{for}~\beta \omega \ll 1\, .
\ee
The spectral density in the Caldeira--Leggett sense is $J(\omega) =\tfrac{\pi}{2}\omega^3\rho=\gamma\omega^3/(\omega^2+\tau^{-2})$, which is Ohmic above $1/\tau$ and cubic below. Putting everything together, \eqref{eq:S-CM} becomes
\be \label{eq:Lohmic}
L=\partial_t\phi\,\partial_t\phi_{\rm a}+\chi_\psi\,\partial_t\psi\,\partial_t\psi_{\rm a}-\gamma\,\Phi_{\rm a}\partial_t\Phi+\frac{i\gamma}{\beta}\,\Phi_{\rm a}^2 \, ,
\ee
which is the Brownian particle plus the compensator field \eqref{eq:Sfull} at $A_\mu=0$.

\section{Foliation vs threading decomposition} \label{app:thread_vs_foliation}

\begin{figure}[h]
\centering
\includegraphics[width=1\textwidth]{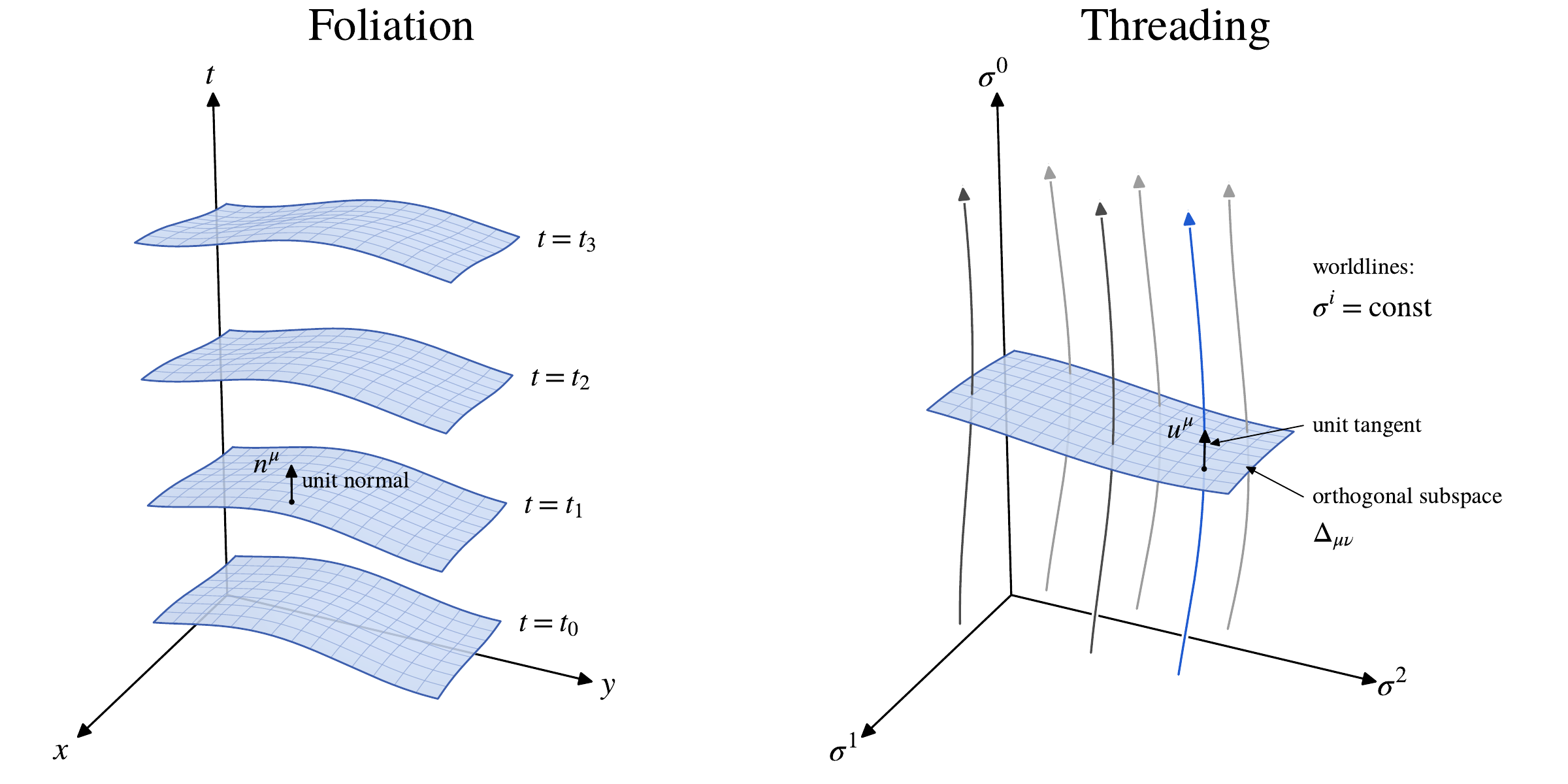}
\caption{Foliation vs threading decomposition. The two decompositions are complementary to each other.}
\label{fig:decompositions}
\end{figure}

A spacetime can be split into time and space in two complementary ways, shown in fig.~\ref{fig:decompositions}. In the first method, we choose a scalar function $\phi$ and from its gradient we construct the unit covector $n_{\mu} \propto \partial_\mu \phi$ that is normal to the constant-$\phi$ hypersurfaces, which provide a foliation of the spacetime. The coordinate transformations that preserve the foliation are
\begin{align}
\tilde{t} &= \tilde{t}(t)  \, ,\\ \label{eq:spatial_trans}
\tilde{x}^i &= \tilde{x}^i(t,x^j) \, ,
\end{align}
and the natural objects to describe the spacetime in this decomposition are 
\begin{align}
n_{\mu} \, , \qquad P_{\mu \nu} = g_{\mu \nu} + n_{\mu } n_{\nu} \, , \qquad \gamma_{ij} = g_{ij}  \, ,\qquad \dots
\end{align}
which behave as tensors under time-dependent spatial reparameterizations.

If time is held fixed by a gauge choice, e.g.~by setting the scalar field perturbations to zero, $\delta \phi=0$, then the basis covector $\ud t$ becomes  an invariant object under the remaining  transformations \eqref{eq:spatial_trans}. This allows us to construct objects with free upper 0 indices such as $g^{00}$, hence the unit normal $n_\mu$ also becomes an invariant.  This explains why this type of decomposition is the appropriate one to describe the EFT of inflation \cite{Cheung:2007st}, where the scalar field provides a natural foliation through its constant-value hypersurfaces.

In the second method, we assume a set of observers and construct their worldlines, which are parameterized by $x^i =$ const. These naturally define a timelike vector field tangent to them
\be
u^\mu = (-g_{00})^{-1/2} \delta^\mu_0 \, ,
\ee
which can be used to find the local spatial subspace orthogonal to the thread. Here, the objects that describe the decomposition are
\begin{align}
u^{\mu} \, , \qquad \Delta^{\mu \nu} = g^{\mu \nu} + u^{\mu } u^{\nu} \, , \qquad \gamma^{ij} = g^{ij} \, ,\qquad \dots
\end{align}
which behave as scalars or tensors under space-dependent time reparameterizations. This decomposition naturally describes a fluid, which can be thought of as a collection of moving observers that are equivalent to each other. 

In contrast to the EFT of inflation, an EFT that describes a fluid in the ``fluid unitary gauge'' 
\be
x^i(\sigma) = \sigma^i \, ,
\ee
also requires imposing the internal fluid symmetry, which in the unitary gauge becomes $\tilde{\sigma}^i = \tilde{\sigma}^i(\sigma^j)$. Thus, spatial coordinates cannot be considered fixed, contrary to time in the inflationary unitary gauge, and the inverse spatial metric $g^{ij}$ is not an invariant, but rather behaves as a spatial tensor. Another difference from the inflationary example is that $g_{00}$ is not an invariant because it does not respect the remaining space-dependent time diffeomorphisms. However, any contraction with the fluid velocity vector becomes invariant, since $u^\mu$ is a vector with respect to arbitrary time diffeomorphisms.

As a final note, the (co)vectors of the two decompositions have a single non-vanishing timelike component in their respective adapted coordinate systems.

\bibliographystyle{JHEP}
\bibliography{eftoi}

\end{document}